%% file: fpss.tex
\documentclass[11pt]{article}

\usepackage{paperstyle}
\input{macros}
\usepackage{array}
\usepackage{tabularx}

\graphicspath{{figures/}}

\newcommand{\notebooksurl}{https://github.com/anscoil/FPSS.jl/tree/v0.1.1/examples/notebooks}

\title{From the beam propagation method to full-wave vectorial solutions:\\ a fixed-point split-step forward model for optical diffraction tomography and nanophotonics}
\shorttitle{From the beam propagation method to full-wave vectorial solutions}
\author[1]{Nicolas Barré}
\affil[1]{Independent researcher}
\email{nicolas.barre@protonmail.com}
\date{December 2026}

\hypersetup{
  pdftitle={From the beam propagation method to full-wave vectorial solutions: a fixed-point split-step forward model for optical diffraction tomography and nanophotonics},
  pdfauthor={Nicolas Barr\'e},
  pdfdisplaydoctitle=true,
}
\begin{document}

\maketitle

\begin{abstract}
The split-step beam propagation method is widely used in microscopy, optical diffraction tomography and optical design for its simplicity, since it needs only fast Fourier transforms and pointwise products.
Its usual forms are scalar and one-way, so that they neglect polarization and reflections.
We show that the same structure extends to a full-wave solver of the vectorial Maxwell equations, the fixed-point split-step (FPSS) method.
In each slice, the field is advanced by exact elementary steps around a homogeneous reference medium.
The reflections follow from alternating forward and backward passes through the structure, each propagating the light only in its own direction.
Krylov iterative solvers find the backward field that makes the two passes consistent, in a scheme that stays stable for evanescent waves.
Truncated after a few round trips, it also yields several multislice methods of the literature.
A single code thus spans fast approximate models and the exact solution.
On phantoms of optical diffraction tomography, a model cell and polystyrene beads in water, it is 9 to 18 times more accurate than the beam propagation method in transmission.
Below a mirror, as in reflection-mode imaging, it is 12 to 40 times more accurate on the same phantoms.
It also gives the backscattered field.
On silicon nanopillars, it converges to rigorous coupled-wave analysis.
On a pillar with scalloped sidewalls, it reaches a better accuracy 7 times faster, since it follows the profile where the modal method needs a staircase of layers.
On metasurface supercells, it agrees with a finite-difference time-domain solver.
For a sequence of slightly different structures, as in an optimization, starting each solution from the previous one divides the number of round trips by up to 14, which can make it faster than this time-domain solver.
The code and the notebooks of every result are public.
\end{abstract}

\input{sections/introduction}
\input{sections/theory}
\input{sections/bidirectional}
\input{sections/results}

\input{sections/discussion}
\input{sections/conclusion}
\input{sections/availability}
\input{sections/backmatter}

\appendix
\input{sections/appendix_general}
\input{sections/appendix_implementation}

\bibliographystyle{unsrtnat}
\bibliography{refs}

\end{document}

%% file: macros.tex
\usepackage{xspace}

\newcommand{\vect}[1]{\bm{#1}}                 %
\newcommand{\op}[1]{\mathcal{#1}}              %
\newcommand{\mat}[1]{\mathsf{#1}}              %

\newcommand{\Ev}{\vect{E}}
\newcommand{\Hv}{\vect{H}}
\newcommand{\Et}{\vect{E}_{\perp}}              %
\newcommand{\Ht}{\tilde{\vect{H}}_{\perp}}      %
\newcommand{\Hn}{\tilde{H}}                     %
\newcommand{\Dzn}{D_z}                          %
\newcommand{\kt}{\vect{k}_{\perp}}              %
\newcommand{\epsr}{\varepsilon_{\mathrm{g}}}     %
\newcommand{\Deps}{\Delta\varepsilon}           %
\newcommand{\Dz}{\Delta z}                      %
\newcommand{\er}[1]{\varepsilon^{\mathrm{g}}_{#1}} %
\newcommand{\nck}{\check{\vect{k}}}             %

\newcommand{\dd}{\mathrm{d}}
\newcommand{\ii}{\mathrm{i}}

\newcommand{\nablat}{\nabla_{\perp}}

\newcommand{\transp}{^{\mathsf{T}}}
\newcommand{\adj}{^{\dagger}}
\newcommand{\norm}[1]{\left\lVert #1 \right\rVert}
\newcommand{\inner}[2]{\left\langle #1, #2 \right\rangle}

\newcommand{\epsbar}{\bar{\varepsilon}_{\perp}}  %
\newcommand{\tauz}{\vect{\tau}_{z\perp}}           %
\newcommand{\taup}{\vect{\tau}_{\perp z}}           %

%% file: sections/introduction.tex
\section{Introduction}
\label{sec:introduction}

The split-step beam propagation method (BPM) is one of the most widely used tools of wave optics.
It advances a field through an inhomogeneous medium slice by slice, alternating a propagation step in a homogeneous reference medium, applied in Fourier space, with a local correction applied in real space.
It was introduced for optical beams by Feit and Fleck~\cite{feit1978}, and long before for electrons under the name of multislice~\cite{cowley1957}.
The scheme now underlies the beam propagation and wave propagation methods~\cite{brenner1993}, multislice ptychography~\cite{maiden2012} and optical diffraction tomography~\cite{kamilov2015,chowdhury2019,lim2019,zhu2022}.
It also serves the inverse design and characterization of volume optics written in glass by femtosecond lasers~\cite{barre2021tomo,barre2022grin,barre2023apve}.
Its appeal comes from its structure.
Each step costs a few fast Fourier transforms and pointwise products, the memory scales with a single transverse field, consecutive components of an optical system chain naturally, and the whole computation is easy to differentiate for inverse problems.

This simplicity comes with well-known approximations.
The field is propagated in one direction only, so that reflections are ignored.
Most implementations are scalar, and evanescent waves are either discarded or handled by ad hoc filtering.
Older variants are also paraxial, a restriction that the wide-angle Pad\'e propagators~\cite{hadley1992} and the split-step non-paraxial (SSNP) method of Sharma and Agrawal~\cite{sharma2004} have since lifted.
Each of these approximations has been relaxed in some work.
Vectorial wave propagation methods~\cite{fertig2010} and a vectorial multislice model built on the dyadic Green function~\cite{mu2023birefringent} account for polarization in the forward direction.
Bidirectional beam propagation methods add reflections, by repeated forward and backward sweeps~\cite{kaczmarski1988,fertig2011}, by global transfer matrices solved directly or with Krylov methods~\cite{rao1999,rao2000,shishodia2007,bhattacharya2013}, by scattering operators~\cite{ho2001}, or by Krylov solvers on the fields at the interfaces of piecewise-invariant sections~\cite{lu2002,jamid2009}.
However, these bidirectional methods rely on approximate local reflection coefficients, on rational approximations of the square root of an inhomogeneous operator, or on transfer matrices that grow exponentially for evanescent waves.
None of them combines a full vectorial treatment, an exact propagator and a stable solution of the boundary-value problem in continuously varying media.

At the other end of the spectrum, full-wave solvers make no physical approximation but give up the structure of split-step propagation.
Modal methods such as the rigorous coupled-wave analysis~\cite{moharam1981,liu2012s4,schubert2023fmmax} diagonalize a dense eigenvalue problem in each layer.
Finite-difference time-domain solvers~\cite{oskooi2010,mahlau2026} march the whole volume in time, and the convergent Born series~\cite{osnabrugge2016,kruger2017,vettenburg2019} iterates on the volume with a damped homogeneous Green function.
These volumetric solvers have no preferred direction, and they impose the radiation condition through absorbing layers and the illumination through volume sources, which makes them harder to compose with the propagation codes used in imaging and system design.
The convergent Born series has been adopted in tomography to avoid the approximations of these forward models, among which the scalar field of the SSNP~\cite{lee2022mbs}.
In the numerical analysis of the Helmholtz equation, domain decomposition methods with forward and backward sweeps~\cite{gander2019,zepeda2016polarized} occupy an intermediate position, since they have a preferred direction but solve volumetric subdomains.

This paper asks how far the split-step beam propagation scheme can be refined without losing its structure, and shows that it can be carried all the way to a full-wave method for the vectorial Maxwell equations.
The result makes no physical approximation, its only errors being those of the discretization and of the splitting, and, for isolated objects, those of the absorbing band at the edges of the window.
It keeps the operations of split-step propagation, Fourier transforms and pointwise products, and it remains composable.
Two ingredients make this possible.
The first concerns the propagator.
Following Sharma and Agrawal, we write the propagation as a first-order system for a state that is continuous across the slices.
This state is the doublet $(E, \partial_z E)$ in the scalar case, and the transverse components $(E_x, E_y, H_x, H_y)$ of the electric and magnetic fields in the vectorial case.
We split the permittivity around a homogeneous reference, so that the only square root ever taken is that of the reference medium, diagonal in Fourier space.
For isotropic media, and more generally when $z$ is a principal axis, all the local corrections then take the form of shears, which update one half of the state from the other half and are integrated and inverted exactly.
The general anisotropic case, which we derive in \cref{app:anisotropic} but do not implement, adds a transport term.
A Cayley step integrates it to second order while keeping the exact inversion and the flux conservation of the shears.
The second ingredient concerns the boundary-value problem itself.
Instead of composing transfer matrices across the domain, we store the backward amplitudes along the domain and solve for them as the fixed point of a round-trip operator.
The round trip propagates each component only in the direction in which it decays or keeps its amplitude.
This fixed point is a linear system, which we solve with Krylov methods.
We call the reference medium the gauge.
Its choice does not change the exact solution, but it governs the convergence of the fixed point and the size of the splitting error, and we give practical guidelines for it.

The same construction yields more than the exact solution.
The fixed point can be stopped after a few round trips, or run in the real gauge of the surrounding medium with the evanescent orders filtered out.
It can also be run in a transfer form, whose unknown reduces to the ends of each component.
It then reproduces the approximate schemes that imaging, seismology and integrated optics developed independently.
Among them are the multislice scheme with an exact propagator, the one-return approximation of De Wolf and Wu~\cite{dewolf1985,wu2003} and the forward SSNP used in tomography~\cite{lim2019,zhu2022}.
One method and one implementation thus span the range from these fast models to the full-wave solution, by changing a few ingredients rather than the code.
We call this method the fixed-point split-step (FPSS) method, and \cref{sec:bidirectional-hierarchy} labels its variants.
Each variant states what it neglects and what it costs, so that the user can choose the one that a problem requires, and measure on a given sample what a cheaper model loses.

Vectorial propagation methods are usually validated against the Mie theory, often for glass spheres in air.
We test the method in two opposite regimes, against references that are exact or converged far beyond the method's own accuracy.
At low contrast, we take phantoms of optical diffraction tomography in water, a homogeneous sphere, a model cell, a polystyrene bead and a cluster of such beads.
Their fields are computed in transmission, at oblique incidence and below a mirror as in reflection-mode tomography, and compared with the multiple-sphere $T$-matrix method.
This is the regime where split-step propagation is already the tool of choice, as the forward model of the reconstruction, and where reflections or polarization are currently neglected.
We do not reconstruct any sample.
We measure instead how far each forward model is from Maxwell's equations, for the models of the hierarchy and for the beam propagation method.
This error bounds the accuracy of any reconstruction that relies on the model, whatever its regularization.
At high contrast, we choose a resonant grating whose reflection reaches unity at a guided-mode resonance, and unit cells of high-contrast dielectric nanopillars, the building blocks of locally periodic metasurfaces~\cite{arbabi2015,pestourie2018}.
Both are compared with rigorous coupled-wave analysis, and supercells of such pillars with finite-difference time-domain simulations.
These structures exercise every ingredient of the method at once, polarization, evanescent waves, multiple reflections and strong contrast, and they are chosen to establish its accuracy rather than to define its scope.

\begin{figure}[t]
  \centering
  \includegraphics{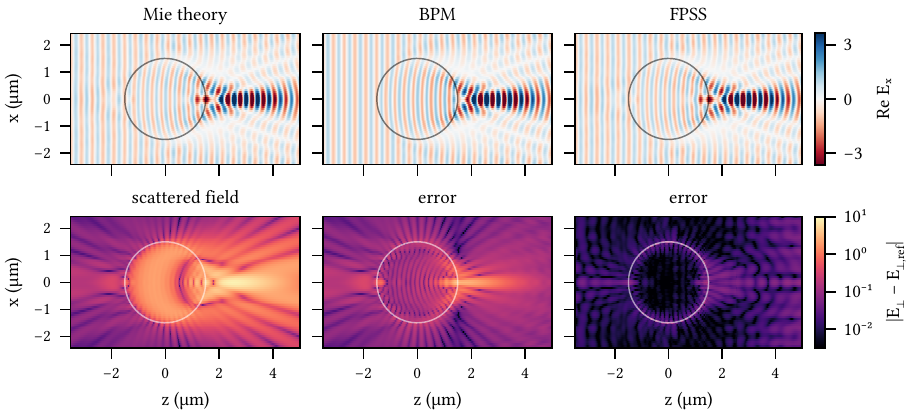}
  \caption{Field around a polystyrene bead of diameter 3\,\textmu m in water ($n = 1.59$ and $1.33$,
    $\lambda_0 = 532$\,nm), lit along $z$ and polarized along $x$, on the plane $y = 0$. Top:
    $\operatorname{Re} E_x$ from the Mie theory, the beam propagation method (BPM) and the
    converged vectorial FPSS. Bottom: the scattered field of the Mie solution and the errors of
    the two models against it, all on the transverse field and on a common log scale.
    \href{\notebooksurl}{Notebook 01}.}
  \label{fig:fields}
\end{figure}

On the tomographic phantoms, the converged vectorial solution is 9 to 18 times more accurate than the beam propagation method in transmission, and 12 to 40 times below a mirror.
It also gives the field backscattered by the sample, which neither the beam propagation method nor the forward SSNP provides.
The forward SSNP is not systematically more accurate than the beam propagation method, since its obliquity factor $1/\cos\theta$ corrects the scattering of one polarization and overestimates that of the other (\cref{sec:results-tomography}).
On the polystyrene bead of \cref{fig:fields}, the beam propagation method gets its overall shape right, but its error is a sizable fraction of the scattered field, about ten times that of the converged FPSS.
On the grating and the nanopillars, the method converges to rigorous coupled-wave analysis at the level of the uncertainty of this reference, and it is 7 times faster on a pillar with scalloped sidewalls, whose cross-section varies along $z$.
On supercells of 100 pillars, it agrees with a finite-difference time-domain solver at a comparable cost on a regular layout.
On a disordered layout, it is two to three times slower from scratch, but starting from the solution of a nearby problem makes it up to six times faster than this time-domain solver.

The paper is organized as follows.
\Cref{sec:theory} derives the split-step scheme with exact sub-steps for scalar fields and for vectorial fields in media of which $z$ is a principal axis, and \cref{app:general} extends it to a general anisotropic tensor and to arbitrary oblique incidence.
\Cref{sec:bidirectional} formulates the bidirectional problem as a fixed point, discusses the slicing and the role of the gauge, describes the hierarchy of models and outlines the implementation.
The proof of the flux conservation and the details of the hierarchy are in \cref{app:complements}, and the details of the implementation in \cref{app:implementation}.
\Cref{sec:results} presents the validation on the tomographic phantoms and on the nanophotonic structures, and \cref{sec:discussion} discusses the convergence, the warm start, the differentiability and the limitations of the method.

%% file: sections/theory.tex
\section{Split-step formulation of Maxwell's equations}
\label{sec:theory}

This section starts from the split-step beam propagation scheme that is widely used for scalar fields.
It then derives the scheme of exact sub-steps for the full vectorial problem, on which the bidirectional method of \cref{sec:bidirectional} builds.
We consider time-harmonic fields under the convention $e^{-\ii\omega t}$, in non-magnetic media ($\mu = \mu_0$), and we write $k_0 = \omega/c = 2\pi/\lambda$ for the vacuum wavenumber.
The magnetic field is normalized as $\tilde{\Hv} = \eta_0 \Hv$, where $\eta_0 = (\mu_0/\varepsilon_0)^{1/2}$ is the vacuum impedance, so that both fields have the same unit.

The systems we study occupy a computational domain $0 < z < L$, inside which the relative permittivity $\varepsilon$ may vary arbitrarily, from a single component, such as a metasurface, to a whole optical system modeled end to end.
It is bounded by two homogeneous half-spaces, $z < 0$ and $z > L$.
The fields obey a boundary-value problem in $z$.
The boundary conditions prescribe the field incident from the input medium at $z = 0$, and the field incident from the output medium at $z = L$, which is usually zero.
These conditions have a precise meaning because the outer media are homogeneous.
Only in a medium invariant along $z$ does the field split without ambiguity into components traveling toward $+z$ and toward $-z$.
The incoming ones are then specified, and the outgoing ones are left free.
We introduce this decomposition in \cref{sec:theory-scalar,sec:theory-vectorial}, and \cref{sec:bidirectional} writes the boundary conditions with it.

To solve the problem numerically, we cut the domain into $N_z$ slices of thickness $\Dz = L/N_z$ and sample the permittivity once per slice.
The subscript $\perp$ denotes the transverse coordinates $x$ and $y$, so that $\vect{r}_\perp = (x, y)$ and $\nablat = (\partial_x, \partial_y)\transp$.
We write $\nablat$ in the Fourier basis, where it becomes $\ii\kt$, and $\kt = (k_x, k_y)\transp$ is the transverse wavevector.
\Cref{sec:theory-discretization} discusses the conditions that this choice imposes at the edges of the transverse window.

\subsection{Scalar case}
\label{sec:theory-scalar}

In the scalar approximation, a field component $E$ obeys the Helmholtz equation $\partial_z^2 E + \nablat^2 E + k_0^2 \varepsilon E = 0$.
Following Sharma and Agrawal~\cite{sharma2004}, we write it as a first-order system for the field and its derivative in $z$, which we scale as $\Hn = \partial_z E/(\ii k_0)$ so that both have the same unit.
For a field polarized along $x$ and invariant along $x$, the scalar equation is exact and $\Hn$ is the normalized magnetic component $\Hn_y$.
The scalar system is then a special case of the vectorial one of \cref{sec:theory-vectorial}, whose notation we use from the start.
We split the permittivity around a constant reference $\epsr = n_0^2$, so that the contrast $\Deps = \varepsilon - \epsr$ appears as a separate operator.
The doublet $\Phi = (E, \Hn)\transp$ then obeys
\begin{equation}
  \partial_z \Phi = \ii(\op{M}_{\mathrm{g}} + \op{K}) \Phi,
  \qquad
  \op{M}_{\mathrm{g}} = \begin{pmatrix} 0 & k_0 \\ (k_0^2 \epsr + \nablat^2)/k_0 & 0 \end{pmatrix},
  \qquad
  \op{K} = \begin{pmatrix} 0 & 0 \\ k_0 \Deps & 0 \end{pmatrix}.
  \label{eq:scalar-system}
\end{equation}
The operator $\op{M} = \op{M}_{\mathrm{g}} + \op{K}$ generates the evolution of the doublet along $z$, as a Hamiltonian generates an evolution in time, and we call it the generator of the system.
The reference medium has no physical meaning of its own, since the exact solution does not depend on it, and we therefore also call it the gauge, whence the subscript of $\epsr$ and $\op{M}_{\mathrm{g}}$.
The reference operator $\op{M}_{\mathrm{g}}$ describes propagation in the homogeneous medium $\epsr$ and is diagonal in the transverse Fourier basis.
There, its lower-left entry becomes $k_z^2/k_0$, where $k_z = (k_0^2 \epsr - |\kt|^2)^{1/2}$ is taken on the branch $\operatorname{Im} k_z \ge 0$.
For each $\kt$, its eigenvalues are $\pm k_z$, and its eigenvectors are $(1, \pm Y)\transp$.
Here $Y = k_z/k_0$ is the ratio of $\Hn$ to $E$ in a forward plane wave, which thin-film optics calls the admittance of the medium.
The amplitudes of the field on these eigenvectors,
\begin{equation}
  E^{\pm} = \frac{1}{2}\left(E \pm \frac{\Hn}{Y}\right) = \frac{1}{2}\left(E \pm \frac{\partial_z E}{\ii k_z}\right),
  \qquad
  E = E^+ + E^-,
  \qquad
  \Hn = Y (E^+ - E^-),
  \label{eq:scalar-modes}
\end{equation}
are the forward and backward components of the field relative to the reference medium, $E^+$ propagating or decaying toward $+z$ and $E^-$ toward $-z$.
We apply the exponential $e^{\ii\op{M}_{\mathrm{g}}\Dz}$ in this basis, where it simply multiplies $E^\pm$ by $e^{\pm\ii k_z\Dz}$.
The same exponential is usually expanded as a matrix of $\cos(k_z\Dz)$, $k_z\sin(k_z\Dz)$ and $\sin(k_z\Dz)/k_z$~\cite{sharma2004,lim2019,zhu2022}, which needs no branch of the square root.
However, the entries of this matrix grow as $\cosh(\kappa\Dz)$ for an evanescent order, with $\kappa = \operatorname{Im} k_z$, and a decaying field becomes the difference of growing terms.
The modal basis avoids this cancellation.
The choice of branch that it requires is precisely what separates the forward and backward components, on which \cref{sec:bidirectional} builds.

The perturbation $\op{K}$ is local in real space.
Since it updates $\Hn$ from $E$ and leaves $E$ unchanged, it is nilpotent, $\op{K}^2 = 0$, and its exponential is exact at first order,
\begin{equation}
  e^{\ii\op{K}\Dz} = I + \ii\Dz\,\op{K},
  \qquad\text{that is}\qquad
  \Hn \leftarrow \Hn + \ii\Dz\, k_0 \Deps\, E ,
  \label{eq:scalar-kick}
\end{equation}
which reads $\partial_z E \leftarrow \partial_z E - \Dz\, k_0^2 \Deps\, E$ for the unscaled derivative, and which we call the kick.
Each part of the generator is thus integrated exactly on its own, and \cref{sec:theory-splitting} composes them into one step per slice.

\subsection{Vectorial case}
\label{sec:theory-vectorial}

In the vectorial case, the derivative $\partial_z\Et$ is no longer a magnetic component alone, since Faraday's law adds to it the gradient of $E_z$.
Like $E_z$ itself, it is discontinuous across an interface normal to $z$.
In contrast, the tangential components of both the electric and the magnetic fields are continuous.
As in the $4\times 4$ formalism of Berreman~\cite{berreman1972}, we therefore take these four tangential components as the state of the system,
\begin{equation}
  \Psi = (E_x, E_y, \Hn_x, \Hn_y)\transp = (\Et, \Ht),
  \qquad
  \Et = (E_x, E_y)\transp,
  \qquad
  \Ht = (\Hn_x, \Hn_y)\transp,
  \label{eq:state}
\end{equation}
which we write in two blocks of two components.
The scalar doublet $(E, \Hn)$ is the restriction of this state to the pair $(E_x, \Hn_y)$, and we write the evolution of $\Psi$ in the same form, $\partial_z \Psi = \ii\op{M}\Psi$.
We derive the generator $\op{M}$ for media in which $z$ is a principal axis of the permittivity tensor, around an isotropic reference.
In such media, the tensor has no entries that couple the transverse and longitudinal components of the field.
This case contains the isotropic media, and it is the one implemented in our code.
\Cref{app:anisotropic} derives the general tensor and reference along the same lines.

\subsubsection{Maxwell's equations in transverse form}

When $z$ is a principal axis, the permittivity tensor has the block form
\begin{equation}
  \varepsilon = \begin{pmatrix} \varepsilon_{\perp\perp} & 0 \\ 0 & \varepsilon_{zz} \end{pmatrix},
  \label{eq:tensor-blocks}
\end{equation}
where $\varepsilon_{\perp\perp}$ is a $2\times 2$ transverse block.
Two simple objects make the equations more compact, the $90^\circ$ rotation $\mat{R}$ of the transverse plane and the vector $\nck$,
\begin{equation}
  \mat{R} = \begin{pmatrix} 0 & -1 \\ 1 & 0 \end{pmatrix},
  \qquad
  \nck = \begin{pmatrix} k_y \\ -k_x \end{pmatrix}.
  \label{eq:R-and-kcheck}
\end{equation}
We write $\vect{D} = \varepsilon\Ev$ for the displacement, divided by $\varepsilon_0$ so that it has the unit of $\Ev$.
Faraday's and Amp\`ere's laws then read $\nabla\times\Ev = \ii k_0\tilde{\Hv}$ and $\nabla\times\tilde{\Hv} = -\ii k_0\vect{D}$, and their transverse components are
\begin{align}
  \partial_z E_x &= \ii k_0 \Hn_y + \partial_x E_z, &
  \partial_z \Hn_x &= -\ii k_0 D_y + \partial_x \Hn_z, \label{eq:maxwell-x}\\
  \partial_z E_y &= -\ii k_0 \Hn_x + \partial_y E_z, &
  \partial_z \Hn_y &= \ii k_0 D_x + \partial_y \Hn_z. \label{eq:maxwell-y}
\end{align}
The rotation $\mat{R}$ gathers these four equations into the compact form $\partial_z\Et = -\ii k_0\mat{R}\Ht + \nablat E_z$ and $\partial_z\Ht = \ii k_0\mat{R}\vect{D}_\perp + \nablat\Hn_z$.
The longitudinal magnetic field and the longitudinal displacement follow from the $z$ components of the same laws, which we write in Fourier space,
\begin{equation}
  \Hn_z = -\frac{1}{k_0}\,\nck\transp\Et,
  \qquad
  \Dzn = \frac{1}{k_0}\,\nck\transp\Ht .
  \label{eq:longitudinal}
\end{equation}
The longitudinal displacement $\Dzn = (\ii/k_0)(\partial_x\Hn_y - \partial_y\Hn_x)$ thus involves only transverse derivatives of $\Ht$, computed exactly in Fourier space.
The medium enters through the relations
\begin{equation}
  E_z = \frac{\Dzn}{\varepsilon_{zz}},
  \qquad
  \vect{D}_\perp = \varepsilon_{\perp\perp}\Et,
  \label{eq:medium-relations}
\end{equation}
and only the longitudinal field requires a division by $\varepsilon_{zz}(\vect{r})$, in real space.
Once these relations are substituted into \cref{eq:maxwell-x,eq:maxwell-y}, the generator depends on the medium only through the two local quantities $\varepsilon_{\perp\perp}$ and $\varepsilon_{zz}^{-1}$.
It depends on them linearly, which organizes the decomposition that follows.

\subsubsection{Reference operator}

We split the permittivity around an isotropic reference $\epsr I$, where $\epsr = n_0^2$ is a constant, and we write $\Deps = \varepsilon - \epsr I$ for the contrast.
The derivation holds for a complex $\epsr$ as well.
Only the conservation of the flux below requires a real reference, and \cref{sec:bidirectional} uses a small imaginary part to speed up the convergence.
The reference operator $\op{M}_{\mathrm{g}}$ is the generator of \cref{eq:maxwell-x,eq:maxwell-y,eq:medium-relations} in the homogeneous medium $\epsr$.
It is diagonal in the transverse Fourier basis, and for each $\kt$ it takes the form
\begin{equation}
  \op{M}_{\mathrm{g}} = \begin{pmatrix} 0 & \mat{P} \\ \mat{Q} & 0 \end{pmatrix},
  \qquad
  \mat{P} = -k_0\mat{R} + \frac{\kt\,\nck\transp}{k_0\,\epsr},
  \qquad
  \mat{Q} = k_0\epsr\mat{R} - \frac{\kt\,\nck\transp}{k_0}.
  \label{eq:Mg}
\end{equation}
These blocks satisfy $\mat{P}\mat{Q} = \mat{Q}\mat{P} = k_z^2 I$, where $k_z = (k_0^2\epsr - |\kt|^2)^{1/2}$ is the same as in the scalar case.
The eigenvalues of $\op{M}_{\mathrm{g}}$ are therefore $\pm k_z$, each of multiplicity two for the TE and TM polarizations, and its modes take the form $(\Et, \pm\mat{Y}\Et)$, where $\mat{Y} = \mat{Q}/k_z$ is the admittance matrix.
TE and TM, also called $s$ and $p$ polarizations, denote the field transverse to the plane of incidence spanned by $z$ and $\kt$, respectively for the electric and the magnetic field.
The modes of eigenvalue $+k_z$ and $-k_z$ define the forward and backward components of the state, $\Psi = \Psi^+ + \Psi^-$, and the exponential $e^{\ii\op{M}_{\mathrm{g}}\Dz}$ multiplies each of them by $e^{\pm\ii k_z\Dz}$.

\subsubsection{Perturbation}

By linearity, the perturbation $\op{M} - \op{M}_{\mathrm{g}}$ involves the medium only through the contrast of $\varepsilon_{\perp\perp}$ and that of $\varepsilon_{zz}^{-1}$ with the reference.
These differences are the transverse block $\Deps_{\perp\perp} = \varepsilon_{\perp\perp} - \epsr I$ of the contrast, and the contrast of the inverse longitudinal permittivity, $\Delta(\varepsilon_{zz}^{-1}) = 1/\varepsilon_{zz} - 1/\epsr = -\Deps_{zz}/(\varepsilon_{zz}\epsr)$.
The evolution of the state takes the form
\begin{equation}
  \partial_z\Psi = \ii(\op{M}_{\mathrm{g}} + \op{L} + \op{K})\Psi,
  \label{eq:vector-system}
\end{equation}
with
\begin{equation}
  \op{L}\Psi = \begin{pmatrix} -\ii\nablat\bigl(\Delta(\varepsilon_{zz}^{-1})\,\Dzn\bigr) \\ 0 \end{pmatrix},
  \qquad
  \op{K}\Psi = \begin{pmatrix} 0 \\ k_0\mat{R}\,\Deps_{\perp\perp}\Et \end{pmatrix}.
  \label{eq:LKT}
\end{equation}
The kick $\op{K}$ reads $\Et$ and writes $\Ht$, and it has exactly the form of the scalar kick \cref{eq:scalar-kick}, with $k_0\Deps$ replaced by the matrix $k_0\mat{R}\,\Deps_{\perp\perp}$.
The longitudinal coupling $\op{L}$ is the only new term.
Since $\Dzn$ depends only on $\Ht$, it reads $\Ht$ and writes $\Et$.
It carries the contrast of $\varepsilon_{zz}$ into the longitudinal field, whose transverse gradient enters $\partial_z\Et$ through Faraday's law.
The products by the contrasts are pointwise, in real space, and the derivatives that surround them are evaluated in Fourier space.
Our code writes $\op{L}$ through the contrast of the longitudinal displacement,
\begin{equation}
  \op{L}\Psi = \begin{pmatrix} (\ii/\epsr)\,\nablat\delta \\ 0 \end{pmatrix},
  \qquad
  \delta = \Deps_{zz}E_z = \frac{\Deps_{zz}}{\varepsilon_{zz}}\,\Dzn ,
  \label{eq:L-implemented}
\end{equation}
which is equivalent to \cref{eq:LKT} by the last expression of $\Delta(\varepsilon_{zz}^{-1})$.

When the permittivity is real and symmetric and the reference is real, the propagation preserves the $z$ component of the time-averaged Poynting flux through the transverse window, and so does each part of the generator separately.
With the normalized fields, this flux is proportional to
\begin{equation}
  \mathcal{P}(\Psi) = \operatorname{Re}\int \bigl(E_x\Hn_y^* - E_y\Hn_x^*\bigr)\,\dd^2\vect{r}_\perp = \frac{1}{2}\inner{\Psi}{\mat{J}\Psi},
  \qquad
  \mat{J} = \begin{pmatrix} 0 & -\mat{R} \\ \mat{R} & 0 \end{pmatrix},
  \label{eq:flux}
\end{equation}
where $\inner{\Phi}{\Psi} = \int \Phi\adj\Psi\,\dd^2\vect{r}_\perp$.
The evolution generated by $\op{M}$ preserves this flux if and only if $\mat{J}\op{M}$ is Hermitian, and the same criterion applies to each part of $\op{M}$ on its own (\cref{app:flux}).
For the kick, this holds because $\Deps_{\perp\perp}$ is real and symmetric.
For the longitudinal coupling, it holds because $\Delta(\varepsilon_{zz}^{-1})$ is real and the transverse derivatives are anti-Hermitian for fields that are periodic or vanish at the edges of the window.
With a complex reference, neither the reference step nor the kick and the longitudinal coupling preserve the flux on their own.
Their sum still does, since the generator does not depend on the reference.
The splitting then conserves the flux only up to its own error, which the energy balance measures (\cref{sec:bidirectional-gauge}).

\subsection{Splitting}
\label{sec:theory-splitting}

The reference operator is diagonal in Fourier space, whereas the contrasts multiply the fields point by point in real space.
No basis diagonalizes the whole generator, which is why we split it.
The structure of $\op{L}$ and $\op{K}$ then decides how they can be integrated, and nilpotency plays a central role.
We call shear a linear map of the state of the form $I + \op{N}$ in which $\op{N}$ updates one of the two blocks $\Et$ and $\Ht$ from the other block only, so that $\op{N} = \bigl(\begin{smallmatrix} 0 & \op{B} \\ 0 & 0\end{smallmatrix}\bigr)$ or $\op{N} = \bigl(\begin{smallmatrix} 0 & 0 \\ \op{B}' & 0\end{smallmatrix}\bigr)$.
Because the block that $\op{N}$ reads is never modified, $\op{N}^2 = 0$, and the sub-step $\partial_z\Psi = \ii\op{N}\Psi$ is solved exactly by $e^{\ii\op{N}\Dz} = I + \ii\Dz\,\op{N}$, whose inverse is $I - \ii\Dz\,\op{N}$.
The scalar kick \cref{eq:scalar-kick} is a shear of the doublet in this sense, and so are the vectorial $\op{L}$ and $\op{K}$.
Their sum is not nilpotent, $\op{L}\op{K} \neq 0$, so we apply them separately.
Within the slice $k$, between $z_{k-1}$ and $z_k = k\Dz$, we freeze $\Deps$ at its value in the middle of the slice, which the subscript $k$ of the operators recalls.
We then compose the sub-steps in a symmetric, or Strang, splitting,
\begin{equation}
  \begin{aligned}
    \Psi_k &= \op{S}_k\Psi_{k-1},
    &
    \op{S}_k &= e^{\ii\op{M}_{\mathrm{g}}\Dz/2}\;\op{U}_k\;e^{\ii\op{M}_{\mathrm{g}}\Dz/2},
    \\
    &&
    \op{U}_k &= \bigl(I + \tfrac{\ii\Dz}{2}\op{L}_k\bigr)\bigl(I + \ii\Dz\,\op{K}_k\bigr)\bigl(I + \tfrac{\ii\Dz}{2}\op{L}_k\bigr).
  \end{aligned}
  \label{eq:slice-map}
\end{equation}
The reference step is diagonal in the modal basis of Fourier space, and the kick is a pointwise product in real space.
The longitudinal shear alternates between the two spaces, and is computed in three operations, $\Dzn$ in Fourier space, the product by $\Deps_{zz}/\varepsilon_{zz}$ in real space, and the gradient in Fourier space.
It is nevertheless exact.
The sub-step leaves $\Ht$, and hence $\Dzn$, unchanged, so that nilpotency alone makes $I + \ii\Dz\,\op{L}_k$ exact in any basis.
Each slice thus costs a fixed number of two-dimensional FFTs.
In the scalar case, $\op{L}$ is absent and the slice map reduces to $\op{S}_k = e^{\ii\op{M}_{\mathrm{g}}\Dz/2}(I + \ii\Dz\,\op{K}_k)\,e^{\ii\op{M}_{\mathrm{g}}\Dz/2}$, which is the split-step scheme of Sharma and Agrawal~\cite{sharma2004} written in the modal basis and in symmetric form.

The slice map therefore has an exact inverse, made of the inverse sub-steps in reverse order, which the backward pass of \cref{sec:bidirectional} applies.
Since the sequence of sub-steps reads the same in both directions, the splitting error is of second order in $\Dz$, and it is the only error of the scheme for the sampled permittivity.
In a stack of $N$ slices, the half reference steps of two neighboring slices merge into one full step, so that the stack applies
\begin{equation}
  e^{\ii\op{M}_{\mathrm{g}}\Dz/2}\,\op{U}_N\,e^{\ii\op{M}_{\mathrm{g}}\Dz}\,\op{U}_{N-1}\cdots e^{\ii\op{M}_{\mathrm{g}}\Dz}\,\op{U}_1\,e^{\ii\op{M}_{\mathrm{g}}\Dz/2},
  \label{eq:layer-map}
\end{equation}
which costs one reference step per slice and one more for the whole stack.
Placing the shears at the start of each slice instead would cost an error of first order in $\Dz$, which the symmetric sequence removes for one more longitudinal shear per slice.
The slice map $\op{S}_k$ is a transfer map, and composing such maps across the domain is unstable, because the backward components of evanescent orders, and of all orders in a lossy reference, grow exponentially when they are carried toward $+z$.
\Cref{sec:bidirectional} therefore uses its sub-steps in a scattering ordering instead.

For a general tensor, \cref{app:anisotropic} adds to the generator a transport term.
This term reads the field that it writes and is therefore not a shear, and a Cayley step integrates it while keeping the exact inversion and the flux conservation of the shears.

\subsection{Continuity between slices}
\label{sec:theory-continuity}

The scheme passes the state $\Psi$ from one slice to the next without any interface condition, even where the permittivity jumps.
The interfaces between the slices of the staircase model are all normal to $z$, and across them Maxwell's equations impose the continuity of $\Et$ and $\Ht$, and hence of $\Psi$.
Equivalently, the system $\partial_z \Psi = \ii\op{M}\Psi$ is of first order in $z$ with bounded coefficients, so that its solution is continuous even when $\varepsilon$ is not.
Only $E_z$ and $\Hn_z$ jump, and they are eliminated from the state.
This is also why the doublet $(\Et, \partial_z \Et)$ fails in the vectorial case.
For the same reason, a change of reference tensor between two regions is not an interface, since it changes the basis of the forward and backward components but not the state.
Transverse discontinuities inside a slice concern the transverse operators instead, and the smoothing of \cref{sec:theory-discretization}.

\subsection{Discretization}
\label{sec:theory-discretization}

The transverse fields are sampled on a uniform $N_x \times N_y$ grid over a finite transverse window and transformed by FFT, which imposes periodic conditions on the edges of the window.
Periodic structures, such as metasurface unit cells or supercells, use these conditions directly.
A non-periodic structure is placed in a window large enough for the field that it scatters to be absorbed in a band along the edges (\cref{sec:implementation-isolated}).
Oblique incidences are taken along Fourier orders of the window, for which the incident field is periodic, at the price of angles quantized in steps of $\lambda/(nW)$ in $\sin\theta$ for a window of width $W$.
A carrier of the incident transverse wavevector would lift this restriction for any structure and both directions of propagation, but it is not implemented (\cref{app:oblique}).
The products by the permittivity are collocation products on the grid, using all its frequencies.
Sampling a discontinuous permittivity on the grid slows the convergence with $N_x$ and $N_y$, as it does in modal methods.
When the interfaces do not fall on pixel boundaries, we therefore give each pixel crossed by an interface the effective permittivity tensor of Farjadpour et al.~\cite{farjadpour2006},
\begin{equation}
  \tilde\varepsilon = \langle\varepsilon\rangle\,(I - \vect{n}\vect{n}\transp) + \langle\varepsilon^{-1}\rangle^{-1}\,\vect{n}\vect{n}\transp,
  \label{eq:smoothing}
\end{equation}
where $\vect{n}$ is the unit normal to the interface and the two averages are taken over the pixel.
It is the effective permittivity of a laminate of the two materials parallel to the interface.
The tangential electric field, continuous across the interface, sees the arithmetic mean, and the normal displacement, also continuous, sees the harmonic mean.
This subpixel smoothing cancels the first-order error of the staircase.
Kottke et al.\ extend it to interfaces between anisotropic materials~\cite{kottke2008}.
For a vertical wall, $\vect{n}$ lies in the transverse plane, and $z$ remains a principal axis of $\tilde\varepsilon$, with $\tilde\varepsilon_{zz} = \langle\varepsilon\rangle$.
We compute the fill fraction of each pixel from the tangent line of the nearest wall, which makes $\tilde\varepsilon$ a smooth function of the geometric parameters, a property that matters for gradient-based design (\cref{app:implementation-smoothing}).
For a structure whose cross-section varies along $z$, the smoothing is applied in each slice to the cross-section at mid-height of the slice, with the normal of the wall taken in the transverse plane.
The profile is then resolved as a staircase in $z$ of step $\Dz$, small compared with the transverse pixel in our examples.
The smoothing thus makes the medium anisotropic even when every material is isotropic, but $z$ remains a principal axis, which is why our computations never need the general tensor.
Only a three-dimensional smoothing of an inclined wall would need it (\cref{app:anisotropic}).

%% file: sections/bidirectional.tex
\section{Self-consistent bidirectional propagation}
\label{sec:bidirectional}

The slice map of \cref{sec:theory-splitting} carries the whole state from one plane to the next, and composing it across the domain is unstable.
This section shows how the same sub-steps solve the boundary-value problem stably, without ever composing them, and why the result is the exact solution of the sliced model.

\subsection{Forward and backward amplitudes}
\label{sec:bidirectional-amplitudes}

At every plane, we decompose the state on the modes of the reference medium.
We describe the vectorial case, and the scalar case follows the same lines with one mode in each direction instead of two, the amplitudes $E^\pm$ of \cref{eq:scalar-modes}.
For each transverse wavevector, the reference operator $\op{M}_{\mathrm{g}}$ has four eigenvectors, which split into two pairs of modes, forward and backward, propagating or decaying toward $+z$ and toward $-z$ respectively.
This is all that the construction below uses.
It holds for the isotropic reference of \cref{sec:theory-vectorial}, where the eigenvectors take the closed form $(\Et,\pm\mat{Y}\Et)$.
It also holds for the tilted anisotropic reference of \cref{app:anisotropic}, where they come from a numerical diagonalization instead.
Either way, the bidirectional scheme developed in this section applies unchanged.
Their amplitudes measure how much of the state travels, or decays, in each direction, relative to the reference medium.
We write $\vect{a}^+$ and $\vect{a}^-$ for the amplitudes of the state on these two pairs of modes, $\mat{V}^\pm$ for the matrices whose columns are the corresponding eigenvectors, and $\Pi^\pm$ for the projections onto them.
Then $\Psi = \mat{V}^+\vect{a}^+ + \mat{V}^-\vect{a}^-$ and $\vect{a}^\pm = \Pi^\pm\Psi$.
These amplitudes are a change of basis of the state, not an approximation, and they are relative to the reference on purpose.
Inside an inhomogeneous medium, the field has no intrinsic split into waves traveling toward $+z$ and toward $-z$.
The amplitudes $\vect{a}^\pm$ are therefore auxiliary variables of the scheme, which change with the gauge while the state $\Psi$ and the solution do not.
They coincide with the incident, reflected and transmitted fields only in the homogeneous outer media, and only if the reference is that medium.
Let $\Lambda^\pm$ hold the eigenvalues of $\op{M}_{\mathrm{g}}$ for the two pairs of modes.
For the isotropic reference of \cref{sec:theory-vectorial}, these reduce to the two values $\Lambda^+=k_z$ and $\Lambda^-=-k_z$, shared by both polarizations.
Over a distance $\Dz$ in the reference medium, the forward amplitudes are multiplied by $e^{\ii\Lambda^+\Dz}$, and the backward ones by $e^{-\ii\Lambda^-\Dz}$ when they are carried toward $-z$.
Both factors have a modulus at most one, so that every component keeps its amplitude or decays when it is propagated in its own direction.
Propagated against it, an evanescent component grows as $e^{\kappa\Dz}$, which is the instability of the transfer map.

The same decomposition states the boundary conditions.
In the homogeneous input medium, the forward amplitudes at $z = 0$ are those of the incident field, and in the output medium the backward amplitudes at $z = L$ are those of the field incident from the right, usually zero.
These incoming amplitudes are the data of the problem and do not change during the solution, whereas the outgoing amplitudes, reflected at $z = 0$ and transmitted at $z = L$, are unknown.
When the reference of the domain differs from the outer medium, the state is still continuous at $z = 0$ and $z = L$.
The continuity of $\Psi$ then determines the outgoing amplitudes from the incoming ones, through the transmission and reflection coefficients between the two references.
This is an exact change of basis, not a physical interface.

\subsection{The round trip}
\label{sec:bidirectional-roundtrip}

Following \cref{eq:layer-map}, the slice $k$ applies its shears on the plane $\zeta_k = z_{k-1} + \Dz/2$ in its middle.
Consecutive planes are $\Dz$ apart, and the faces of the domain are $\Dz/2$ from the first and the last plane.
Each plane has two sides, $\zeta_k^-$ before the shears and $\zeta_k^+$ after them.
The shears relate them through $\Psi(\zeta_k^+) = \op{U}_k\Psi(\zeta_k^-)$, where $\op{U}_k$ is the product $(I + \tfrac{\ii\Dz}{2}\op{L}_k)(I + \ii\Dz\,\op{K}_k)(I + \tfrac{\ii\Dz}{2}\op{L}_k)$ of \cref{eq:slice-map}.
The unknown of the problem is the set $\vect{x}$ of the backward amplitudes $\vect{x}_k = \vect{a}^-(\zeta_k^-)$ on the planes of the domain.
The forward amplitudes $\vect{a}^+(\zeta_k^+)$ would serve equally well as unknown, with a round trip that starts with the backward pass.
Both sets together would give a system twice as large, which we do not use.
From this set, a round trip computes a new set $\vect{x}'$ in two passes, and the problem is solved when $\vect{x}' = \vect{x}$.

The forward pass starts from the incident field, propagated over $\Dz/2$ to the first plane, $\Psi(\zeta_1^-) = \mat{V}^+ e^{\ii\Lambda^+\Dz/2}\,\vect{a}^+_{\mathrm{in}} + \mat{V}^-\vect{x}_1$.
We write it for an input medium equal to the reference, and otherwise the change of basis above applies.
The pass then repeats three operations in each slice,
\begin{equation}
  \begin{aligned}
    \Psi(\zeta_k^+) &= \op{U}_k\,\Psi(\zeta_k^-),
    \qquad
    \vect{a}^+_k = \Pi^+\Psi(\zeta_k^+),
    \\
    \Psi(\zeta_{k+1}^-) &= \mat{V}^+ e^{\ii\Lambda^+\Dz}\,\vect{a}^+_k + \mat{V}^-\vect{x}_{k+1}.
  \end{aligned}
  \label{eq:forward-pass}
\end{equation}
The shears act on the full state, as in the slice map.
Only the forward part of the result is then propagated, in its own direction, and stored as $\vect{a}^+_k$, while the backward part at the next plane is read from $\vect{x}$.
After the last plane, the forward amplitudes propagate over $\Dz/2$ to $z = L$ and leave the domain as the transmitted field, where the backward amplitudes take the incoming values $\vect{a}^-_{\mathrm{out}}$.

The backward pass is symmetric.
It starts from the last plane, $\Psi(\zeta_N^+) = \mat{V}^+\vect{a}^+_N + \mat{V}^- e^{-\ii\Lambda^-\Dz/2}\,\vect{a}^-_{\mathrm{out}}$, and goes through the slices in reverse order,
\begin{equation}
  \begin{aligned}
    \Psi(\zeta_k^-) &= \op{U}_k^{-1}\,\Psi(\zeta_k^+),
    \qquad
    \vect{x}'_k = \Pi^-\Psi(\zeta_k^-),
    \\
    \Psi(\zeta_{k-1}^+) &= \mat{V}^+\vect{a}^+_{k-1} + \mat{V}^- e^{-\ii\Lambda^-\Dz}\,\vect{x}'_k.
  \end{aligned}
  \label{eq:backward-pass}
\end{equation}
It applies the inverse shears, extracts and stores the new backward amplitudes, propagates them toward $-z$ and recombines them with the forward amplitudes stored by the forward pass.
After the first plane, the backward amplitudes $\vect{x}'_1$ propagate over $\Dz/2$ to $z = 0$ and leave the domain as the reflected field.

\begin{figure}[t]
  \centering
  \includegraphics{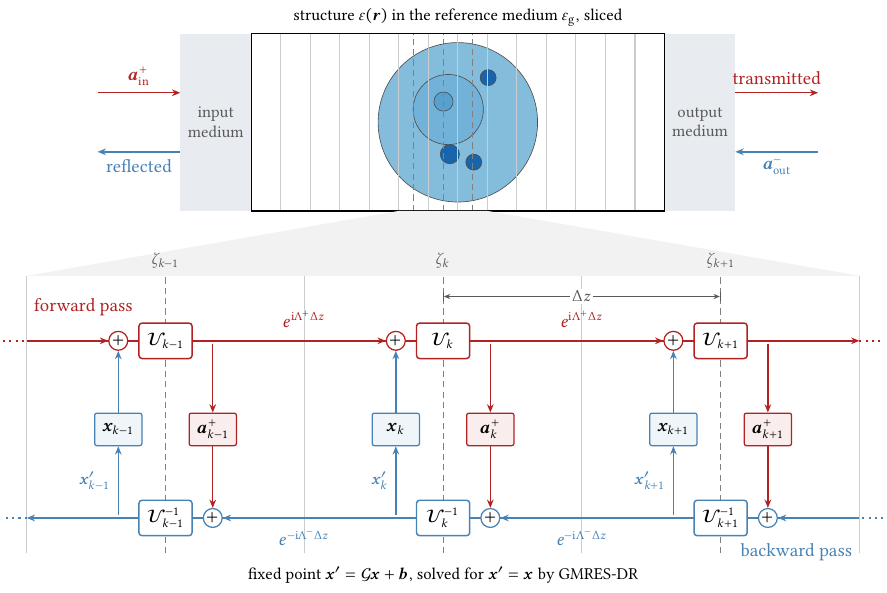}
  \caption{The round trip. Top: the domain, here a model cell made of nested spheres, sliced in its reference
    medium between the outer media, with its incoming and outgoing amplitudes. Bottom: three
    consecutive planes. The forward pass (red) applies the shears and carries the forward
    amplitudes toward $+z$. The backward pass (blue) applies the inverse shears and carries the
    backward amplitudes toward $-z$. On each plane, each pass stores the amplitudes that travel
    with it and reads those of the other pass. The backward amplitudes $\vect{x}_k$ sit before
    the shears, the forward ones $\vect{a}^+_k$ after them.}
  \label{fig:method}
\end{figure}

\Cref{fig:method} summarizes the two passes.
Neither pass ever propagates a component against its own direction, so that no amplitude grows, whatever the evanescent content of the field.

Each pass reads the components that travel against it from the storage of the other pass, which is the ordering of a scattering matrix~\cite{li1996,ho2001} applied plane by plane, without any matrix being assembled.
Every operation of the round trip is linear in the stored amplitudes and in the incident fields, so that the round trip splits into two parts,
\begin{equation}
  \vect{x}' = \op{G}\vect{x} + \vect{b}.
  \label{eq:roundtrip}
\end{equation}
With zero incident fields, the round trip returns only $\op{G}\vect{x}$, the new backward amplitudes that the stored ones $\vect{x}$ produce through the structure in one round trip.
From $\vect{x} = 0$, it returns only $\vect{b}$, those that the incident fields produce in one round trip.

It remains to show that the fixed point is the solution of the sliced model, which is not obvious, since each pass uses only half of the relations of each slice.
The converse is immediate.
Any solution of the sliced model satisfies all these relations, so its backward amplitudes are a fixed point of the round trip.
When $I - \op{G}$ is invertible, which solving for the fixed point presupposes, this fixed point is unique.
It is then the solution of the sliced model, the one that composing the slice maps would give in exact arithmetic.
The bidirectional ordering therefore adds no error of its own to that of the sliced model, except for the interpolation of \cref{sec:bidirectional-slicing} when not every plane is stored.

\subsection{Solution of the fixed point}
\label{sec:bidirectional-fixedpoint}

We solve the linear system $(I - \op{G})\vect{x} = \vect{b}$ with Krylov methods, each product by $\op{G}$ being one round trip without incident fields.
Repeating the round trip, $\vect{x} \leftarrow \op{G}\vect{x} + \vect{b}$, sums the Neumann series of $\op{G}$, which orders the solution by the number of reflections, like the Bremmer series~\cite{dehoop1996}.
This series converges only when the spectral radius of $\op{G}$ is less than one.
Nothing guarantees this condition, and resonant structures in particular violate it.
The grating of \cref{sec:results-grating} violates it in TE, since a diffraction order is evanescent in the reference but propagates in its high-index ridges.

Krylov methods use the same products as the Neumann series, but combine them better.
After $k$ round trips, the series adds the vectors $\vect{b}, \op{G}\vect{b}, \dots, \op{G}^{k-1}\vect{b}$ with equal weights.
A Krylov method looks for the solution among all the combinations of these vectors, which span the Krylov subspace, and chooses the weights that reduce the residual.
It can thus converge where the series diverges.
Krylov methods differ in the number of these vectors that they store.
GMRES~\cite{saad1986} minimizes the residual over the whole subspace, which requires storing one vector per iteration.
It is the most robust method, and restarting it after a fixed number of iterations bounds its memory.
Short-recurrence methods such as BiCGSTAB~\cite{vandervorst1992} and IDR($s$)~\cite{sonneveld2008} update the solution from a few vectors only, so that their memory does not grow with the iterations.
They do not minimize the residual, and their convergence is irregular and can stall on difficult spectra.
They converge when the gauge is well chosen (\cref{sec:bidirectional-gauge}), and \cref{sec:discussion-convergence} shows when they suffice.
A Krylov solver can also report convergence on a wrong result, when the round trip amplifies some components so much that the residual it updates no longer matches the true one.
We met this with slices well beyond the limit of \cref{eq:stiffness} (\cref{sec:bidirectional-slicing}) and with a real reference in which an order is at grazing incidence (\cref{sec:bidirectional-gauge}).
One more round trip from the solution gives the true residual $\|\op{G}\vect{x} + \vect{b} - \vect{x}\|$ at little cost.

The round trip has the structure of the substructured double-sweep Schwarz method from the numerical analysis of the Helmholtz equation~\cite{gander2019}.
There too, the unknown holds the interface data of one direction, and each product by the iteration operator is a forward and a backward sweep.
The correspondence would hold for an unusual decomposition, whose subdomains are the slabs of reference medium between two planes and whose interfaces are the shears, which then carry the whole medium.
If it holds, the convergence theory of optimized Schwarz methods may explain the role of the gauge, which we leave to future work.
Forward and backward sweeps were introduced for bidirectional propagation by Kaczmarski and Lagasse~\cite{kaczmarski1988} as a Neumann iteration, and Rao et al.~\cite{rao1999} solved the bidirectional problem with Krylov methods on transfer matrices.
What our formulation adds is the combination of exact sub-steps in continuously varying media, the scattering ordering without any local solve, and the full vectorial treatment.

\subsection{Slice thickness and stored planes}
\label{sec:bidirectional-slicing}

Three different requirements constrain the slicing, and only the first concerns the accuracy of the result.
The first is the splitting error, of second order in $\Dz$, which the orders that carry the observable fields control.
A convergence study in $\Dz$ checks it, as one checks a modal method in the number of layers or a time-domain solver in the grid resolution.

The second concerns the conditioning of the fixed point, through the orders of the grid with the largest transverse wavevectors.
These are the orders far outside the light cone, $|\kt| \gg k_0 n$.
They decay along $z$ at the rate $\kappa \approx |\kt|$ in every medium, and we call them quasi-static.
When $\Dz$ exceeds a threshold, we observe that the number of iterations of the Krylov solver rises sharply.
The threshold decreases with the pixel, since dividing $\Delta x$ and $\Delta y$ by $m$ requires dividing $\Dz$ by $m$.
This gives the condition
\begin{equation}
  \kappa_{\max}\,\Dz \lesssim C,
  \qquad
  \kappa_{\max} = \pi\,(\Delta x^{-2} + \Delta y^{-2})^{1/2},
  \label{eq:stiffness}
\end{equation}
where $C$ is a constant of order one for the structures of this paper.
It depends on the structure and on the gauge, and we do not derive it.
For a given structure, we find it by increasing $\Dz$ until the number of iterations starts to rise.
In other words, a slice must be thinner than about one decay length of the fastest quasi-static order.
On the grating of \cref{sec:results-grating}, the iteration counts of all the grids fall on a single curve of $\kappa_{\max}\Dz$.
A larger window at the same pixel does not tighten the condition, but it adds orders close to grazing incidence, which slow down the solver (\cref{sec:bidirectional-gauge}).
Refining $\Dz$ beyond the splitting requirement barely changes the observables, while the number of iterations decreases markedly.

The third requirement concerns memory, and it follows from the second.
Since the slice count is set by the conditioning rather than by the variation of the field, the backward amplitudes need not be stored on every plane.
We store them on planes evenly spread and at most $n_{\mathrm{st}}$ slices apart.
Both passes rebuild the others by cubic Lagrange interpolation in $z$ from the four nearest stored planes, with fixed weights, so that the round trip remains affine.
With $n_{\mathrm{st}} = 1$, the scheme above is recovered, whereas with $n_{\mathrm{st}} > 1$ the interpolation adds an error, which a convergence study in $n_{\mathrm{st}}$ measures.
The interpolation does not reduce the computation, since each round trip still visits every slice.
It divides the length of the unknown, and hence the memory of the Krylov solver, by $n_{\mathrm{st}}$.

\subsection{Role of the gauge}
\label{sec:bidirectional-gauge}

The gauge does not change the exact solution, but it changes the convergence of the solver.
We know of no rule that gives the best gauge beforehand, and we give the guidelines that our experience supports.

The real part of $n_0$ should lie between the lowest and the highest index of the structure, away from both.
A reference equal to one of them converges poorly or not at all.
The geometric mean of the extreme indices is a reasonable starting point.
When the structure is made mostly of the low-index medium, a lower value can converge much faster.
The number of iterations varies slowly around its minimum, so that a few short runs suffice to choose it.

A small imaginary part of $n_0$ makes the solver more robust.
The decomposition into forward and backward amplitudes divides by $k_z$, which vanishes for an order at grazing incidence in a real reference, and the imaginary part keeps $k_z$ away from zero.
It also speeds up the convergence, and solvers of short recurrence such as BiCGSTAB can converge with it where they fail without it.
Its effect is largest in wide windows, whose dense set of orders always places some of them close to grazing incidence.
Its price is a lossy reference step, so that the splitting no longer conserves the flux.
The energy balance $R + T$ then shows a defect, proportional to $\operatorname{Im}(n_0)$, which vanishes with the splitting error as $\Dz$ decreases.
We take the smallest imaginary part with which the solver converges well, 0.01 to 0.02 for small cells and weak contrasts and about 0.1 for wide windows and strong contrasts.
The energy balance, or a run without object, measures the bias.

\subsection{A hierarchy of models}
\label{sec:bidirectional-hierarchy}

Four ingredients turn the fixed point into the approximate schemes of the literature, the number of round trips, the scattering or transfer form, the gauge and a filter.
We label the resulting variants of the fixed-point split-step method, FPSS, with three marks.
A prefix, s or v, gives the scalar or vectorial field.
A letter, S or T, gives the scattering or transfer form.
An index gives the number of round trips.
The gauge and the filter are not in the label, and are specified with each result.

In the scattering form S, the unknown is the set of backward amplitudes stored on the planes, as above.
In the transfer form T, a component has no state of its own.
It carries across each step the components that travel against each pass, as a transfer map does, which requires cutting the evanescent ones, since they would grow, unless the steps are short enough for them.
Only the amplitudes on the planes at its ends enter the fixed point, so that the unknown shrinks from a volume to these two planes.
The two forms can be chained in a system, one per component.

The index $n \geq 1$ counts the round trips from $\vect{x} = 0$, which is also the cost of the model.
The first $n - 1$ round trips sum the Neumann series up to $\vect{x} = \sum_{k < n - 1}\op{G}^k\vect{b}$.
The last one computes the outputs, the transmitted field from $\vect{x}$ in its forward pass and the reflected field from the next term of the series in its backward pass.
Each pass adds one reflection, so that the transmitted field of $n$ round trips keeps the terms with up to $2(n - 1)$ reflections, and the reflected field those with up to $2n - 1$.
This count places the truncations among the known approximations below.
These partial sums define approximate models, not a method of solution, since the series may diverge (\cref{sec:bidirectional-fixedpoint}).
The Krylov methods of \cref{sec:bidirectional-fixedpoint} obtain the converged fixed point whatever the convergence of the series.
Unlike the fixed point, the truncations depend on the gauge.
They are physical approximations only when the reference is real and equal to the medium that surrounds the structure, such as the immersion medium of a biological sample.
In any other gauge, the components that they discard also carry part of the propagation in this medium.
Even in the real gauge of the medium, an inclusion denser than the medium amplifies at every pass the orders that are evanescent in the medium but propagate in the inclusion.
The truncations then need a low-pass filter that removes these orders, $|\kt| > k_0 n_0$, after each modal step, even for contrasts of a few percent (\cref{app:implementation-isolated}).
This filter changes the problem rather than its discretization, and the orders that it removes are lost for the result.
The converged solution needs no filter.

The first round trip, FPSS-S1, holds two familiar approximations, one in each output.
Its forward pass keeps the forward scattering and discards the backward components that the shears generate.
Its transmitted field is thus that of a multislice scheme with the exact propagator of the reference and the exact first-order scattering.
This scattering includes the obliquity factor $1/\cos\theta$ for scalar fields, and also the polarization factor for vectorial fields (\cref{sec:results-tomography}), as in the vectorial multislice model of Mu et al.~\cite{mu2023birefringent}.
Its backward pass carries these discarded components, the vector $\vect{b}$, to the input without reflecting them again.
Its reflected field is thus the one-return approximation of De Wolf and Wu~\cite{dewolf1985,wu2003}.
FPSS-S2 adds the double reflections to the transmitted field and is the lowest truncation that corrects it for the reflections.
The truncations FPSS-S$n$ have the structure of the bidirectional beam propagation methods of Kaczmarski and Lagasse~\cite{kaczmarski1988} and of Fertig~\cite{fertig2011}, which repeat forward and backward sweeps a number of times fixed in advance.
However, the sweeps of these methods rely on local approximations, a phase element and Fresnel coefficients evaluated with the local index.
The forward pass of FPSS-T1 is the forward SSNP used in tomography~\cite{lim2019,zhu2022}, which computes no reflected field.
The backward pass of FPSS-T1 propagates the state at the output back to the input.
This state holds the transmitted field and the backward part that the end of the domain returns, which is zero in a matched medium.
The reflected field is the backward part of the state obtained at the input.
The transmitted fields of FPSS-S1 and FPSS-T1 neglect the backscattering in two different ways and differ at second order in it, so that they nearly coincide for weak contrasts.
FPSS-T solves the transfer form for the reflected field at the input, as the transfer-matrix methods of Rao et al.~\cite{rao1999} and of Shishodia and Sharma~\cite{shishodia2007} do with approximate propagators.
Finally, FPSS-S gives the solution of the sliced model.
\Cref{tab:hierarchy} summarizes the variants, and \cref{app:hierarchy} details the correspondence with the SSNP.

\begin{table}[htbp]
  \centering
  \small
  \caption{Variants of the fixed-point split-step method (FPSS), for scalar (sFPSS) or vectorial
    (vFPSS) fields. The last of the $n$ round trips computes the outputs, the
    transmitted field $T$ and the reflected field $R$. Without index, Krylov methods solve the
    fixed point. The truncations are physical approximations only in the real gauge of the
    surrounding medium, once the orders evanescent in this medium are filtered out. Each
    correspondence designates the closest variant, not an identity. vFPSS-T is not implemented.}
  \label{tab:hierarchy}
  \newcolumntype{L}{>{\raggedright\arraybackslash}X}
  \newcolumntype{P}[1]{>{\raggedright\arraybackslash}p{#1}}
  \begin{tabularx}{\linewidth}{@{}l P{2.3cm} L L P{1.2cm}@{}}
    \toprule
    Variant & Solution & Neglected & Closest in the literature & Results \\
    \midrule
    FPSS-S1 & one round trip & all reflections in $T$, multiple ones in $R$
      & $T$: multislice beam propagation~\cite{feit1978,kamilov2015,chowdhury2019}, with
        the exact propagator and first-order scattering, vectorial in~\cite{mu2023birefringent}. $R$: one
        return~\cite{dewolf1985,wu2003}. Before a mirror, double-pass
        multislice~\cite{zhu2026rmsbp}
      & \cref{fig:tomo} \\ \addlinespace
    FPSS-S$n$ & $n$ round trips & more than $2(n - 1)$ reflections in $T$,
      more than $2n - 1$ in $R$
      & partial sums of the Bremmer series~\cite{dehoop1996}, sweeps
        of~\cite{kaczmarski1988,fertig2011}
      & \cref{fig:tomo}, $n = 2$ \\ \addlinespace
    FPSS-S & Krylov & nothing beyond the discretization
      & scattering operators~\cite{ho2001}, here never assembled
      & all \\ \addlinespace
    FPSS-T1 & one round trip & evanescent components against each pass, zero reflected field assumed at the input
      & $T$: SSNP~\cite{sharma2004,lim2019,zhu2022}. Before a mirror, double-pass SSNP
      & \cref{fig:tomo}, scalar \\ \addlinespace
    FPSS-T & Krylov on a small unknown & evanescent coupling between slices
      & transfer matrices~\cite{rao1999,rao2000,shishodia2007,bhattacharya2013}
      & none \\
    \bottomrule
  \end{tabularx}
\end{table}

\subsection{Implementation}
\label{sec:implementation}

The method is implemented in FPSS.jl, a Julia package whose kernels run unchanged on CPU and GPU, and which is available with the notebooks that reproduce the results of this paper (see \hyperref[sec:availability]{Code and data availability}).
FPSS.jl extends to bidirectional propagation the unidirectional split-step components of FluxOptics.jl~\cite{barre2026fluxoptics}, a library of differentiable optical simulation developed by the author (\url{https://github.com/anscoil/FluxOptics.jl}), and it is meant to be integrated into this library.
It provides all the variants of \cref{tab:hierarchy} for scalar fields, and all but the transfer form for vectorial fields.
A system is a sequence of components between two sources.
The source in the input medium emits the incident field and collects the reflected field, and the one in the output medium collects the transmitted field.
The components are inhomogeneous domains sampled in slices, free propagation in a homogeneous medium, and mirrors.
Each component carries its own reference medium, and the system inserts between consecutive references a flat interface that applies the reflection and transmission coefficients of their modes (\cref{app:implementation-system}).

A round trip costs a few two-dimensional FFTs per slice (\cref{app:implementation-cost}).
Its unknown holds the backward amplitudes of all the stored planes, so that each vector of the Krylov basis is a volume.
The solver, rather than the field, therefore sets the memory.
It ranges from a few vectors for the short-recurrence methods to 40 to 120 for GMRES with deflated restarting (GMRES-DR)~\cite{morgan2002}, which can store them in reduced precision (\cref{sec:discussion-convergence,app:implementation-solver}).

\phantomsection
\label{sec:implementation-isolated}
The Fourier basis makes the transverse window periodic, so that the field scattered by an isolated object would reenter through the opposite edge.
An absorbing band along the edges of the window prevents it.
At every slice of both passes, the band damps the difference between the field and an analytic background, such as the incident wave (\cref{app:implementation-isolated}).

%% file: sections/results.tex
\section{Results}
\label{sec:results}

\Cref{tab:synthesis} lists the test cases, from the weakly contrasted phantoms of optical diffraction tomography to the high-contrast structures of nanophotonics, each against a reference that is exact or converged far beyond the accuracy of the method.
The settings, the intermediate results and the studies that this section summarizes are in the notebooks of FPSS.jl (see \hyperref[sec:availability]{Code and data availability}).
Computations on CPU use six cores of a Ryzen 5 5600X, and computations on GPU an RTX 4070 with 12~GB of memory.
Times are those of the solutions for both incident polarizations, without the compilation of the code, except in \cref{fig:warmstart}, which concerns a single polarization.

\begin{table}[t]
  \centering
  \small
  \caption{The test cases, from optical diffraction tomography to nanophotonics, with what each one
    tests, its reference and the location of its results.}
  \label{tab:synthesis}
  \newcolumntype{L}{>{\raggedright\arraybackslash}X}
  \begin{tabularx}{\linewidth}{@{}L L L l@{}}
    \toprule
    Structure & Tested & Reference & Where \\
    \midrule
    sphere, bead, cluster of beads, cell & weak to strong contrast, isolated objects
      & multiple-sphere $T$-matrix method (MSTM) & \cref{fig:tomo}, nb.\ 01, 02 \\ \addlinespace
    the same below a mirror & multiple reflections & MSTM, image theorem
      & \cref{fig:tomo,fig:fields-mirror}, nb.\ 01, 02 \\ \addlinespace
    resonant grating & narrow resonance, walls across pixels & rigorous coupled-wave analysis (FMMAX~\cite{schubert2023fmmax})
      & \cref{fig:highcontrast}, nb.\ 03 \\ \addlinespace
    straight and scalloped pillars & index step of 2.5, vertical profile & FMMAX
      & \cref{fig:highcontrast}, nb.\ 04 \\ \addlinespace
    supercells of $10 \times 10$ pillars & deviation from local periodicity, size
      & finite-difference time-domain (FDTDX~\cite{mahlau2026}) & \cref{fig:supercells}, nb.\ 05 \\ \addlinespace
    sequences of nearby problems & warm start & FPSS from zero
      & \cref{fig:warmstart}, nb.\ 06 \\
    \bottomrule
  \end{tabularx}
\end{table}

\subsection{Phantoms of optical diffraction tomography}
\label{sec:results-tomography}

Optical diffraction tomography reconstructs a sample from the fields that it transmits or reflects, and its forward model must be cheap enough to be differentiated inside a reconstruction.
The multislice beam propagation method~\cite{kamilov2015,chowdhury2019} and the forward SSNP~\cite{lim2019,zhu2022} serve this purpose.
In reflection mode, on a reflective substrate, tomography has used the modified Born series~\cite{li2025reflection}, transfer functions~\cite{li2026substrate} and rMSBP, a multislice method with a double pass through the sample~\cite{zhu2026rmsbp}.
We compute the fields that such a forward model must predict, on typical phantoms, and measure how far each model of \cref{tab:hierarchy} is from Maxwell's equations.

\paragraph{Phantoms and reference.}
The phantoms are made of spheres in water ($n = 1.33$), illuminated at $\lambda_0 = 532$~nm.
The first is a homogeneous sphere of radius 2~\textmu m and index 1.37.
The second is a model cell of diameter 10~\textmu m, computed at normal incidence and at $30^\circ$.
Its cytoplasm, of index 1.36, holds an off-center nucleus of index 1.37 with a nucleolus of index 1.39, and three lipid droplets of radius 0.5 to 0.6~\textmu m and index 1.48.
The third is a polystyrene bead of radius 1.5~\textmu m and index 1.59, the usual calibration object of tomography, which delays the light by about 9~rad through its center.
The last is a cluster of seven such beads of radius 0.5~\textmu m in two layers, in which the light scatters from bead to bead.
For spheres, nested or not, the multiple-sphere $T$-matrix method gives the solution of Maxwell's equations as a series of vector spherical waves.
We compute it with MSTM~\cite{mackowski2011mstm,mackowski2014nested,mstm4} on two planes 1~\textmu m before and behind the object, which carry the reflected and the transmitted fields.
MSTM stops its Mie series too early in a medium, since its criterion~\cite{wiscombe1980} uses the size parameter in vacuum, which spoils the backscattered near field.
Once this truncation is corrected, MSTM agrees with the Mie theory~\cite{prahl2026miepython} on single spheres to about $6\times 10^{-5}$ on both planes.
In front of a mirror, the reference follows from the image theorem, applied to the object and its mirror image under the incident wave alone.

\paragraph{Models and errors.}
All the models work on the same voxel map, in a periodic window whose edges absorb the scattered field (\cref{sec:implementation-isolated}), so that they see the isolated object of the reference.
We compare the truncations S1 and S2 and the converged solution S of the vectorial method, and the converged scalar solution sFPSS-S.
We also compare the forward SSNP, which is the transmitted field of sFPSS-T1, and the angular-spectrum BPM, with its phase screens divided by $\cos\theta$ at oblique incidence.
Below a mirror, the BPM and the SSNP make a double pass, as in rMSBP~\cite{zhu2026rmsbp}.
The errors are taken on the component of the field along the incident polarization, in the pupil of a water-immersion objective of numerical aperture 1.2, as the root mean square over the two incident polarizations.
The error of the transmitted field $T$ is relative to the scattered field, $\norm{T - T_{\mathrm{ref}}}/\norm{T_{\mathrm{ref}} - T_{\mathrm{inc}}}$, and that of the reflected field $R$ is relative to the reference, $\norm{R - R_{\mathrm{ref}}}/\norm{R_{\mathrm{ref}}}$.
We give them in percent, so that a model that ignores the object, or its reflection, scores 100\%.
Below a mirror, $R$ is the returned field minus that of the mirror alone.
The truncations use the real gauge of water, as \cref{sec:bidirectional-hierarchy} requires, with the filter $|\kt| \le k_0 n_0$ for the cell and the beads, whose lipid droplets and polystyrene would otherwise make them fail.
The converged solutions need no filter.
They use the real gauge of water for the sphere, and a slightly lossy gauge for the other phantoms, with $\operatorname{Im}(n_0) = 0.02$ for the cell and 0.1 for the beads.

\begin{figure}[t]
  \centering
  \includegraphics{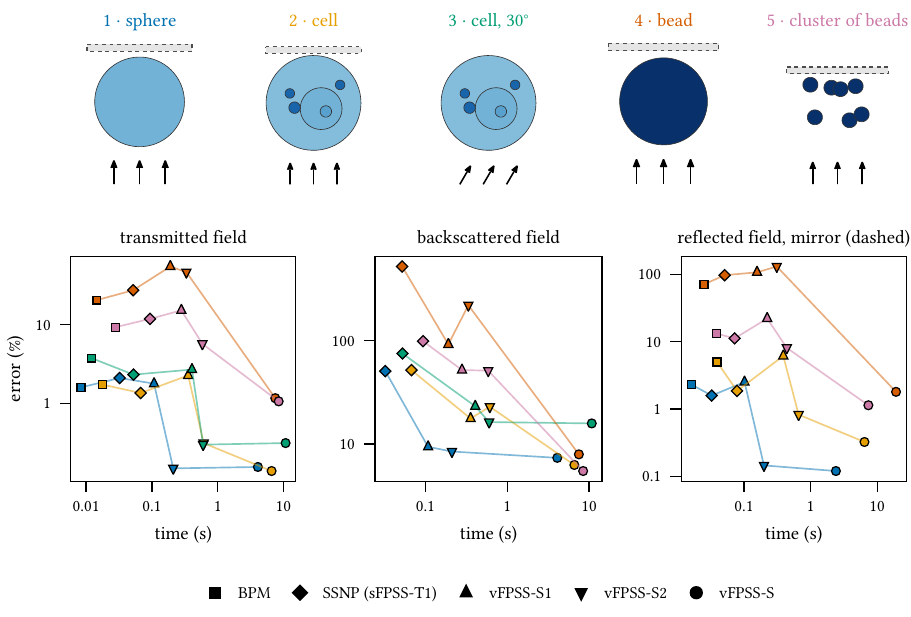}
  \caption{Phantoms of optical diffraction tomography, compared with MSTM. Top: the phantoms projected
    on the plane $xz$, shaded by index from water (1.33) to polystyrene (1.59), and the incident
    plane wave. Bottom: error of each model, in percent, against its computing time, on the transmitted
    field, on the backscattered field, and on the reflected field when a perfect mirror (dashed)
    closes the domain above the phantom. A model is absent where it does not compute the field. \href{\notebooksurl}{Notebooks 01 and 02}.}
  \label{fig:tomo}
\end{figure}

\paragraph{Transmitted field.}
On the transmitted field, the converged vectorial solution is 9 to 18 times more accurate than the BPM, with errors of 0.14 to 1.2\%.
\Cref{fig:tomo} plots these errors against the time on the GPU.
For the weak phantoms, two round trips suffice, S2 matching the converged solution on the sphere and on the cell at $30^\circ$, and coming within 0.2\% of it on the cell at normal incidence.
On the beads, the BPM and the SSNP fail, with errors of 9 to 27\%, and only the converged solution remains accurate, at about 1\%, as \cref{fig:fields} shows on the single bead.
The truncations cannot replace it there, since in the real gauge they amplify at every pass the orders that are evanescent in water but propagate in polystyrene.
Even with the filter $|\kt| \le k_0 n_0$, S1 and S2 stay at errors of about 50\% on the single bead, and the second round trip helps only on the cluster, where it still leaves several percent.

\paragraph{Polarization and the scalar models.}
Most of the gain of the vectorial solution comes from the polarization rather than from the reflections.
The converged scalar solution separates these two contributions, which the forward scalar models both neglect.
On the weak phantoms, it gives about the same errors as the SSNP, so that the reflections are not the issue there.
On the beads, it divides the error of the SSNP by 1.7 to 3.2, so that the multiple reflections matter for strong objects even in a scalar model.
However, the vectorial solution remains about 7 times more accurate than this best scalar solution.

Each scalar model is accurate for one polarization only, as the first-order scattering by a slice of thickness $\Dz$ shows.
At normal incidence, an order that leaves at the angle $\theta$ from the axis receives from a slice a first-order amplitude that grows as $1/\cos\theta$ in the scalar wave equation and does not depend on $\theta$ in the BPM.
Maxwell's equations multiply the scalar amplitude by the polarization factor of dipole scattering, which is $\cos\theta$ in the plane of the incident polarization and one in the perpendicular plane.
The vectorial multislice model of Mu et al.\ includes it through the dyadic Green function~\cite{mu2023birefringent}.
To first order, the BPM is therefore exact for p-polarized scattering and underestimates s-polarized scattering by $\cos\theta$.
The non-paraxial scalar models are exact for s and overestimate p by $1/\cos\theta$, without bound near grazing angles.
At normal incidence, the field scatters in both planes, and the two errors mix.
The obliquity factor $1/\cos\theta$ of the non-paraxial scalar models is thus only half of the correction, the other half being the polarization, and adding it alone trades the error of one polarization for that of the other.
At oblique incidence, the two polarizations separate.
On the cell at $30^\circ$, the SSNP is 2.6 times more accurate than the BPM for the s polarization but barely more accurate for the p polarization.
S2 and the converged solution stay at 0.2 to 0.4\% for both, whereas the converged scalar solution keeps the asymmetry of the SSNP, which thus comes from the scalar model and not from the truncation.
This is why the SSNP, introduced as a more accurate forward model than the BPM~\cite{lim2019,zhu2022}, is not systematically so against a vectorial reference.
It is less accurate on the sphere and on the beads, and slightly more accurate on the cell.
Comparisons in two dimensions, with the field parallel to infinite cylinders~\cite{moser2023idt}, cannot reveal this dependence on the polarization, since the scalar equation is exact in this case.

\begin{figure}[t]
  \centering
  \includegraphics{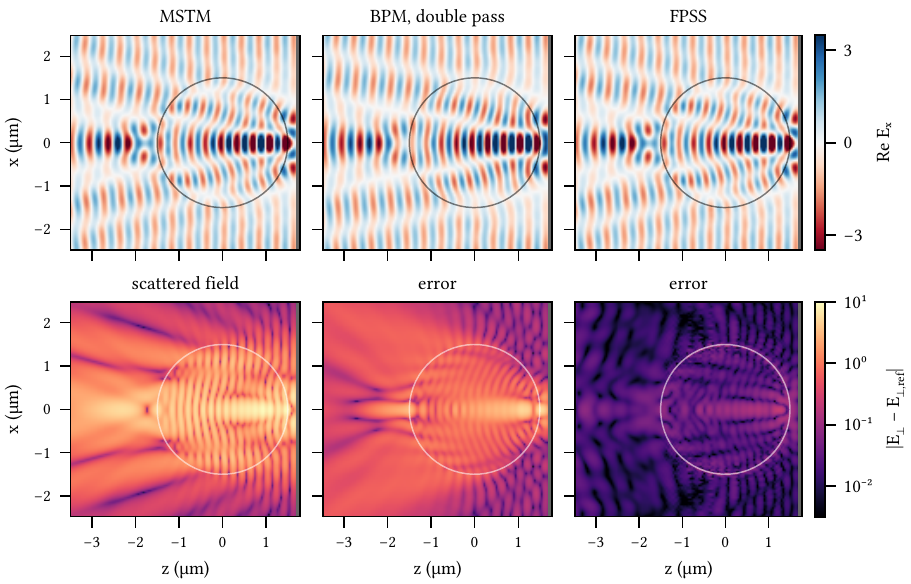}
  \caption{Field of the polystyrene bead of \cref{fig:fields} in front of a perfect mirror (gray),
    placed 0.25\,\textmu m beyond it along $z$, on the plane $y = 0$. Top: $\operatorname{Re}
    E_x$ from MSTM, the beam propagation method in a double pass and the converged vectorial
    FPSS. Bottom: the field scattered by the bead, relative to the incident wave and its
    reflection by the mirror, and the errors of the two models, all on the transverse field.
    MSTM treats the mirror by the image theorem and sums the series of the two spheres directly
    at every point. \href{\notebooksurl}{Notebook 01}.}
  \label{fig:fields-mirror}
\end{figure}

\paragraph{Below a mirror.}
Below a mirror, the converged vectorial solution is 12 to 40 times more accurate than the double pass of the BPM, with errors of 0.12 to 1.8\% on the reflected field.
In reflection-mode tomography, the detected field has crossed the sample twice.
We place a perfect mirror 0.25~\textmu m above each object, as a reflection coefficient of $-1$ on every mode at the end of the domain.
On the weak phantoms, S1, which goes down and up once without any reflection inside the sample, is close to this double pass, as it should be.
The second round trip adds the bounces between the object and the mirror and divides its error by 7 to 18.
On the polystyrene bead, the double pass of the BPM and that of the SSNP fail, with errors of the order of 100\%, whereas the converged solution stays at 1.8\%, as \cref{fig:fields-mirror} shows.
The truncations S1 and S2 fail there too, above 100\%, for the reason given for the transmitted field.
The error of the double pass is as large as the field scattered by the bead, with a median of 0.53 times the incident amplitude on the transverse field, against $1.9\times 10^{-2}$ times this amplitude for the converged solution.

\paragraph{Backscattered field.}
Only the converged vectorial solution gives the backscattered field accurately, with errors of 5.5 to 8\%.
Without a mirror, the field reflected by the object is weak, and neither the BPM nor the forward SSNP computes it.
The backward pass of sFPSS-T1 runs the scheme of the SSNP back from the output (\cref{sec:bidirectional-hierarchy}) and gives errors of 50 to 500\% on this field.
The converged scalar solution gives errors of 40 to 140\%, since the backscattering of a sphere depends on the polarization, which a scalar model cannot represent.
The backscattered field comes from the variations of the index along $z$ at the period $\lambda/2n$, so that it depends on the position of the inclined walls of the spheres to a few tens of nanometers.
Its error therefore converges slowly with the pixel, from 7.4 to 6.3\% on the sphere when the pixel is halved from 71 to 36~nm.
On the cell, it also requires the converged solution without filter.
The filtered truncations leave errors of 18 to 23\%, since the lipid droplets reflect light at the grazing angles that the filter removes.

\subsection{Resonant grating and nanopillar unit cells}
\label{sec:results-grating}
\label{sec:results-pillars}

\begin{figure}[t]
  \centering
  \includegraphics{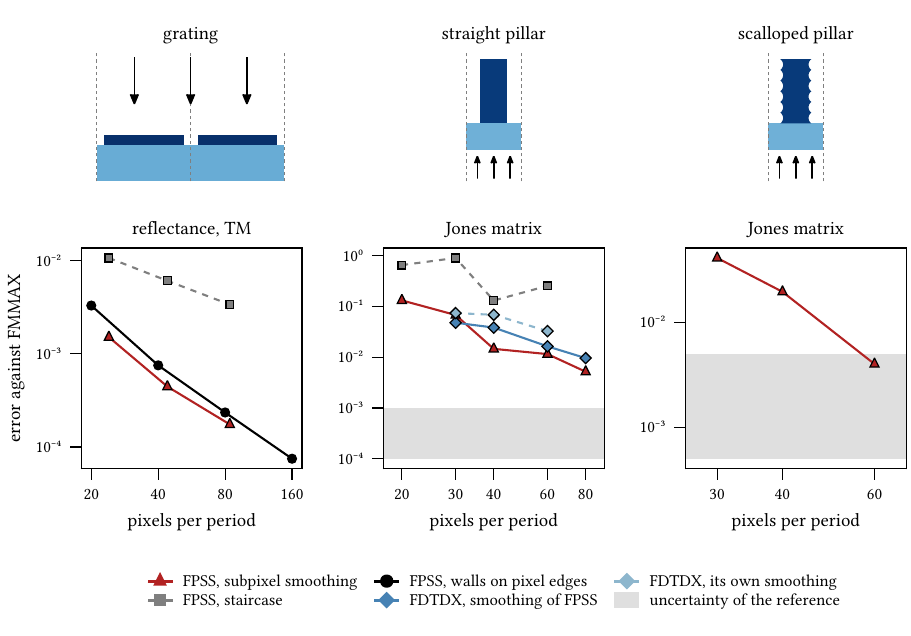}
  \caption{Resonant grating and nanopillar unit cells, compared with FMMAX. Top: two periods of the
    grating, lit from the air, and the straight and scalloped pillars in their unit cell, lit
    from the substrate. Bottom: error against the number of pixels per period, for walls on
    pixel edges and for walls that cut pixels, either with subpixel smoothing or as a staircase.
    Grating: root-mean-square error of the reflectance over the spectrum, in TM. Pillars:
    largest error of the Jones matrix at 0 and $45^\circ$, and FDTDX on the straight pillar.
    Gray: uncertainty of the reference. \href{\notebooksurl}{Notebooks 03 and 04}.}
  \label{fig:highcontrast}
\end{figure}

The grating and the unit cells test the converged vectorial solution at high contrast, against FMMAX in both cases (\cref{fig:highcontrast}).
The grating is a one-dimensional problem whose narrow resonances magnify any error, and the pillars of silicon in their unit cells are the building blocks of metasurfaces.

\paragraph{Resonant grating.}
The grating has lines of index 3.8 that fill 85\% of a period of 0.9~\textmu m, with a thickness of 0.1~\textmu m, on a substrate of index 1.5.
It is illuminated from the air at normal incidence between 0.75 and 1.80~\textmu m.
The thin layer of high index is a waveguide, whose guided-mode resonances drive the reflectance close to one in narrow peaks.
These resonances are a demanding test of the vectorial method at a contrast $\varepsilon = 14.4$ against the air.
The reference is FMMAX with 161 Fourier orders.
FPSS uses the gauge $n_0 = 1.95 + 0.05\ii$, close to the geometric mean of the indices of the lines and the grooves, which minimizes the number of iterations in TM (\href{\notebooksurl}{notebook 03}).
In TE, the field is along the lines, the scalar equation is exact, and the scalar method agrees with the vectorial one to $2\times 10^{-10}$ in a fifth of the time.

On the grating, FPSS converges toward FMMAX at an order of about 1.8 in $\Delta x$, as long as the walls fall on pixel edges or are smoothed.
\Cref{fig:highcontrast} gives the root-mean-square error of the reflectance over the spectrum in TM, where the field crosses the walls.
With the walls on pixel edges and slices that satisfy \cref{eq:stiffness}, the splitting error is negligible.
The error then decreases by a factor of about 40 from 20 to 160 pixels per period.
When the walls cut pixels, a staircase permittivity is of first order, 7 to 20 times less accurate on the same grids.
An isotropic average of $\varepsilon$ over the cut pixels is worse still, since it is the wrong effective permittivity for the field normal to a wall.
The anisotropic smoothing of \cref{eq:smoothing} restores both the order and the accuracy found with the walls on pixel edges.
The grating also verifies the stiffness condition, since the iteration counts of all the grids fall on a single curve of $\kappa_{\max}\Dz$.

\paragraph{Nanopillar unit cells.}
The unit cells are square, of side 600~nm, and hold an elliptical pillar of amorphous silicon ($n = 3.56$) of height 720~nm on a substrate of index 1.452, in air.
They are illuminated at normal incidence from the substrate at $\lambda = 915$~nm, and only the zero order propagates.
The result is its Jones matrix in transmission as the pillar turns by $\theta$ in the fixed cell, which is how a metasurface encodes a geometric phase.
The error is the largest modulus of the difference between the Jones matrices at 0 and $45^\circ$.
FPSS uses the gauge $1.5 + 0.01\ii$ and stores planes at most five slices apart.

On the straight pillar, FPSS converges toward FMMAX with the smoothing, and not without it.
This pillar has a cross-section of $150 \times 300$~nm.
For it, FMMAX is exact along $z$, and its reference, with 1605 terms, is reliable to about $10^{-3}$.
With the smoothing, the error of FPSS decreases by more than an order of magnitude from 20 to 80 pixels per side, to a few $10^{-3}$.
Without the smoothing, the error jumps from one grid to the next as whole pixels enter or leave the pillar, and it shows no convergence on these grids.
We write the same smoothed tensor into FDTDX, at the positions of the Yee grid.
FDTDX then converges toward the same reference with similar errors at the same pixel, which validates it as the reference of \cref{sec:results-supercells}.

FMMAX is faster on the straight pillar, the ideal case of a modal method, a single layer.
For the 19 angles from 0 to $90^\circ$, both codes reach an error of about $10^{-2}$ in less than a minute, and FMMAX remains faster at higher accuracies.

The scalloped pillar reverses this comparison, FPSS being 7 times faster for a better accuracy.
Its cross-section is that of an elliptical mask of $160 \times 340$~nm whose diameters shrink with height by twice an indentation.
This indentation is made of six circular arcs, of sagitta 30~nm over a period of 120~nm, the scalloped sidewall left by a Bosch etching process~\cite{dirdal2020,baracu2021}.
FPSS follows this profile continuously, one cross-section per slice, at no extra cost.
FMMAX approximates it by a staircase of layers and converges slowly with their number, because of the cusps of the profile.
We give FMMAX its best case, solving only the distinct layers of one scallop and chaining the six scallops.
Its reference is extrapolated in the number of layers, with an uncertainty of about $5\times 10^{-3}$.
With 60 pixels per side, FPSS agrees with it to $4\times 10^{-3}$, within this uncertainty, where FMMAX with 96 layers stays at $8\times 10^{-3}$.
For the 19 angles, FPSS then takes 78~s against 557~s for FMMAX.
A profile that does not repeat, such as a tapered wall, would cost FMMAX several times more.

\subsection{Supercells}
\label{sec:results-supercells}

\begin{figure}[t]
  \centering
  \includegraphics{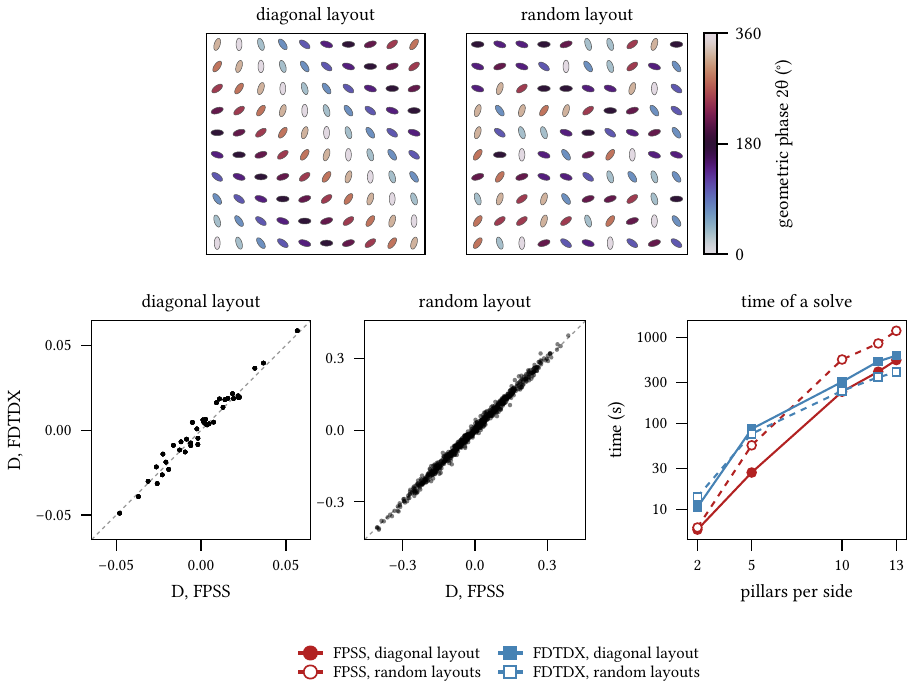}
  \caption{Supercells of $10 \times 10$ scalloped pillars, compared with FDTDX. Top: the diagonal and
    random layouts, each pillar colored by its geometric phase $2\theta$. Bottom left and
    center: real and imaginary parts of the elements of the deviation $D$ from the locally
    periodic approximation, for every pillar of each layout, FPSS against FDTDX. Bottom right: time of the
    solves against the number of pillars per side, with the random layouts averaged over three
    draws at 2 and 5 pillars per side. \href{\notebooksurl}{Notebook 05}.}
  \label{fig:supercells}
\end{figure}

Metasurfaces are usually designed in the locally periodic approximation, which assigns to each pillar the response of its unit cell.
A supercell of rotated pillars measures how much the neighbors change this response, and it is the natural test of an exact solver at the scale where modal methods become impractical.
We take $10 \times 10$ scalloped pillars in a periodic supercell of 6~\textmu m, with the ten angles $0, 18, \dots, 162^\circ$ in two layouts (\cref{fig:supercells}).
In the diagonal layout, the angle grows along the diagonal, as in a geometric-phase deflector, so that the ten pillars of a given angle share the same neighbors.
In the random layout, it is drawn at random from the same ten angles.
Both codes use pixels of 20~nm on the GPU.
FPSS runs in single precision with 456 slices, one stored plane every five, the gauge $1.4 + 0.1\ii$, and GMRES-DR with a basis of 120 vectors stored in half precision, to a relative residual of $10^{-4}$.

FPSS and FDTDX agree on the deviation from the locally periodic approximation, which is what matters for design.
Neither code is exact at this pixel, and we compare them on this deviation.
We fit to the 137 propagating orders of the supercell one Jones matrix per pillar.
The deviation from the locally periodic approximation, $D$, is the difference between the fitted matrix of a pillar and that of its unit cell.
Both are computed by the same code on the same grid, so that their discretization errors largely cancel.
On the diagonal layout, the codes agree on $D$ to $5.9\times 10^{-3}$, although their unit cells differ by $2.7\times 10^{-2}$ (\cref{tab:supercells}).

\begin{table}[t]
  \centering
  \small
  \caption{Agreement of FPSS and FDTDX on the supercells of $10 \times 10$ pillars. The deviation $D$
    from the locally periodic approximation is given as a root-mean-square value in each code, then as the
    root-mean-square difference between the codes and their correlation. The times are those of
    the solves, for both polarizations.}
  \label{tab:supercells}
  \begin{tabular}{@{}l c c c c@{}}
    \toprule
    Layout & rms $D$, FPSS and FDTDX & rms difference & Correlation & Time, FPSS and FDTDX \\
    \midrule
    Diagonal & $2.9\times 10^{-2}$ and $3.1\times 10^{-2}$ & $5.9\times 10^{-3}$ & 0.990 & 270 and 303~s \\
    Random & 0.21 and 0.21 & $1.8\times 10^{-2}$ & 0.997 & 672 and 238~s \\
    \bottomrule
  \end{tabular}
\end{table}

On the random layout, the locally periodic approximation fails, and both codes show it.
There, $D$ is seven times larger, and the codes agree on the diffraction efficiencies to $1.5\times 10^{-2}$.
In both codes, 1.1\% of the transmitted power is then not explained by any model with one Jones matrix per pillar, since the field varies within the cells.
These large deviations are therefore physical.
With neighbors of different orientations, the response of a pillar is no longer that of its unit cell.

FPSS is slightly faster than FDTDX on the diagonal layout and several times slower on the random one (\cref{tab:supercells}).
The difference comes from GMRES-DR, which needs about 2.4 times more products when the light is scattered into all the orders, whereas the cost of a time step does not depend on the layout.
When the pixel and the tolerances of both codes are relaxed, the two reach comparable accuracies in comparable times.

The Krylov basis, rather than the field, sets the memory of FPSS, 10~GB against 3.8~GB for FDTDX.
Storing one plane every ten slices halves each of its vectors, which brings the memory to 5.8~GB and shortens the solves by 15 to 20\% without changing the products.

With the same storage, \cref{fig:supercells} varies the size of the supercell, with random layouts at every size to separate the effect of the size from that of the smoother diagonal layout.
In both layouts, the number of products grows quickly up to $10 \times 10$ pillars and slowly beyond, so that the cost then grows mostly in proportion to the area, as for FDTDX.
FPSS remains slightly faster on the diagonal layout up to $13 \times 13$ pillars, whereas on the random layouts FDTDX is 2.3 to 3 times faster from $10 \times 10$ on.

The imaginary part of the gauge is what makes these times possible.
On the diagonal layout, the number of products decreases steadily as the imaginary part grows from 0.01, and the value 0.1 used here divides it by about four.
It changes $D$ by less than $4\times 10^{-4}$.

%% file: sections/discussion.tex
\section{Discussion}
\label{sec:discussion}

The results raise four questions, which this section takes in turn.
They concern what governs the number of round trips and the choice of the solver, what the fixed point gains when nearby problems are solved in sequence, how it yields gradients, and where the method reaches its limits.

\subsection{Convergence of the fixed point}
\label{sec:discussion-convergence}

The number of round trips spans three orders of magnitude over the results.
The cell converges in 3 to 6 iterations of BiCGSTAB in a lossy gauge, the beads in 6 to 14, and the bead below the mirror in 67 products of GMRES-DR.
The grating and the unit cells take 7 to 42 iterations of GMRES, and the $10 \times 10$ supercells 600 to 1500 products per polarization.
Two quantities govern this count.
The first is the strength of the multiple reflections, which the Neumann series of the fixed point orders one by one, like the Bremmer series~\cite{dehoop1996}.
When this series converges, as for the weak sphere in a real gauge in 14 to 31 terms, the number of significant round trips is the number of reflections that matter.
The Bremmer series has been proven convergent for a real Laplace parameter~\cite{dehoop1996} and in the time domain for smooth media~\cite{gustafsson1999}, where the damping of the complex frequency makes each round trip a contraction.
At a fixed real frequency, its convergence is established only for weak and smooth contrasts~\cite{gustafsson1999}.
On the grating in TE, which is far from this regime, the Neumann series of the fixed point diverges.
The Krylov solver still converges there in a few iterations, acting as a resummation of the series.
The second quantity is the slow modes of the round trip, the orders close to grazing incidence in the reference and the quasi-static orders of \cref{sec:bidirectional-slicing}.
Their number grows with the window, so that the products of the supercells grow quickly up to $10 \times 10$ pillars.

The imaginary part of the gauge is the main lever on both.
A complex shift is a common device of iterative wave solvers, in the convergent Born series~\cite{osnabrugge2016}, the shifted Laplacian preconditioner~\cite{erlangga2004}, complex Robin transmission conditions~\cite{gander2002} and the complex reference of bidirectional propagation~\cite{rao2000}.
There, the damping is usually paid in iterations.
Here, it reduces them, by a factor of four on the supercell.
Its price is a splitting error instead, which the slices control and the energy balance measures.

The choice of the solver follows the difficulty of the problem.
On the phantoms, BiCGSTAB converges in a few tens of products while storing a handful of vectors, and two round trips are often enough for weak objects.
IDR($s$) converges on the phantoms too.
It also converges for the bead below the mirror, where BiCGSTAB fails, with nearly as many products as GMRES-DR (\cref{app:implementation-solver}).
Its price is a few times the memory of BiCGSTAB, which exceeds 12~GB on the cell.
For high-contrast nanophotonic structures, the short-recurrence methods lose their robustness, being several times slower than GMRES-DR or failing.
GMRES-DR then needs a basis of 40 to 120 vectors.
The memory of the solver therefore grows with the difficulty of the problem, from a few copies of the unknown to a hundred.
The simple solvers suffice exactly where split-step propagation is already in use.

\subsection{Warm start}
\label{sec:discussion-warmstart}

The fixed point is solved as a correction of the current state, so that the solution of a nearby problem serves as the initial guess at no extra cost.
This matters wherever many close problems are solved in sequence, in the steps of an optimization, in fine sweeps of a parameter, and for the adjoint solves of a gradient.
A modal method has no such shortcut, since any change of the structure requires the eigenmodes of the changed layers.
A time-domain solver started from the previous fields must still let the transient of the change decay.

\begin{figure}[t]
  \centering
  \includegraphics{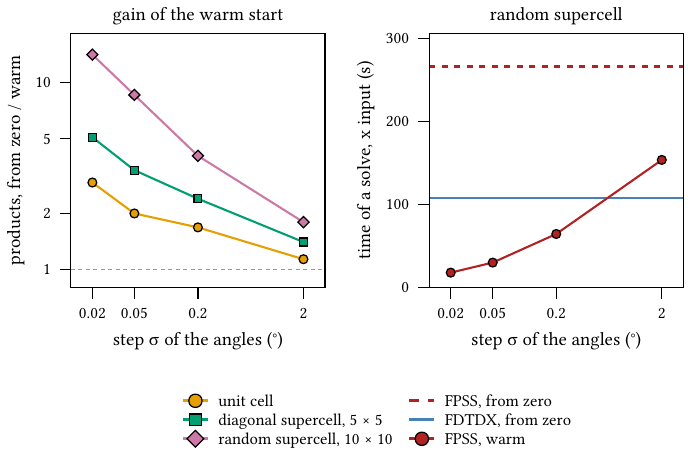}
  \caption{Warm start of FPSS on sequences of nearby problems, every pillar turning by a random angle
    of standard deviation $\sigma$ from one problem to the next. Left: ratio of the number of
    products from a zero initial guess to that from the previous solution, for a unit cell and
    two supercells. Right: time of a solve on the random supercell, for the input polarized
    along $x$ alone, which is about half the time of the two solves counted elsewhere. The solves from
    the previous solution are compared with FPSS from a zero initial guess and with FDTDX.
    \href{\notebooksurl}{Notebook 06}.}
  \label{fig:warmstart}
\end{figure}

We measured the gain on sequences of six problems, as in the steps of an optimization.
From one problem to the next, every pillar turns by its own random angle, of standard deviation $\sigma$.
The sequences concern a unit cell, the diagonal supercell of $5 \times 5$ pillars and the random supercell of $10 \times 10$ pillars of \cref{sec:results-supercells}.
Each solve aims at the absolute residual of the solve of the same problem from a zero initial guess.
The zero orders of the two solves agree to $2\times 10^{-4}$.
Starting from the previous solution divides the number of products, that is of round trips, by a factor that decreases as the step grows (\cref{fig:warmstart}).
For the smallest steps, of $0.02^\circ$, the factor exceeds ten on the random supercell and is about five on the diagonal one, and it falls below two on both for steps of $2^\circ$.
On a unit cell, which converges quickly anyway, the gain is small.
The initial residual is proportional to the step, so that each decade of step saves a decade of residual.
Each saved decade is worth one of the slow decades of a solve from zero, and a slow decade costs more products from the unit cell to the large and disordered supercell.
The warm start therefore pays most where the solves are long, and for the small steps that end a gradient descent.
On the random supercell, on which FDTDX was faster from a zero initial guess, a solve from the previous solution becomes faster than FDTDX, by a factor of about six for the smallest steps.
FDTDX remains faster only for steps of $2^\circ$.
These results support the use of the method for corrections to the locally periodic approximation within an optimization loop.
The Krylov subspace itself could also be carried from one solve to the next.
The 80 harmonic Ritz vectors that GMRES-DR holds at the end of a solve approximate slow modes that change little between nearby problems, and recycling them, as GCRO-DR does~\cite{parks2006}, is the natural continuation.

\subsection{Differentiability}
\label{sec:discussion-gradients}

Inverse problems, from tomography to inverse design, need the gradient of a loss with respect to the permittivity.
The fixed point lends itself to the implicit function theorem, rather than to a differentiation through the iterations of the solver.
This is the adjoint method of electromagnetic inverse design~\cite{molesky2018,hughes2018}, where the constraint is the fixed point equation.
It is also the implicit differentiation of the fixed-point layers of deep equilibrium models in machine learning~\cite{bai2019deq}.
Once the fixed point is found, one more round trip computes the outputs and records the field in every slice.
The gradient of the loss with respect to the outputs defines adjoint incident fields.
The adjoint fixed point involves the adjoint round trip and is solved with the same Krylov methods.
A final adjoint round trip from its solution accumulates the gradient with respect to the permittivity of every slice.
The memory of the gradient is that of one recorded round trip, independent of the number of iterations, and its cost is that of a second solution of the fixed point.
As in the adjoint method, this cost does not depend on the number of permittivity degrees of freedom.
This scheme is implemented for scalar fields.
The test suite of FPSS.jl checks it on a random inhomogeneous index map against central finite differences, along a random direction of all the voxels and voxel by voxel, to a relative $10^{-6}$.
The vectorial case requires no new ingredient, since the adjoint of a shear is a shear and the adjoint of the modal step is already available.
We leave it, with its use for the inverse design of vectorial structures, to future work.

\subsection{Limitations}
\label{sec:discussion-limitations}

Three limits stand out, the memory of the solver, the growth of its cost with the window and the periodicity of the window.
The scope of the code and of the validation, and the scale of the method, are further limits.
The memory of the Krylov solver is the first limit, since each vector of its basis is a volume (\cref{sec:implementation}).
Only the interpolation of \cref{sec:bidirectional-slicing} and the storage of the basis in reduced precision keep the supercells within 12~GB.
The finer pixels that the backscattered field needs make it binding.
The bead with pixels of 36~nm needs about 15~GB, and the cell at $60^\circ$, in the window of 40~\textmu m that the deflected light requires, does not fit in 12~GB even for a single round trip.
Short-recurrence solvers, which store a few vectors, converge on the phantoms.
The transfer form would remove the volume from the unknown altogether (\cref{sec:conclusion}).

The growth of the number of products with the size of the window is the second limit.
The random layout of the supercell marks it, since FDTDX is 2.3 to 3 times faster on it from a zero initial guess.
The warm start of \cref{sec:discussion-warmstart} tempers this limit in an optimization, where the structure changes little from one solve to the next.
On the same layout, a solve from the previous solution is then faster than FDTDX for steps of the angles up to $0.2^\circ$.
For a solve from a zero initial guess, the remedies are those of \cref{sec:conclusion}.

The periodicity of the window is the third limit, since the transverse Fourier basis imposes it.
Isolated objects need an absorbing band and windows wide enough for the scattered field to reach it, which adds to the memory of the first limit.
Oblique incidences are also restricted to the directions of the Fourier orders of the window.
The carrier of \cref{app:oblique} would lift this restriction, as would the rotation of the object and of the field used in multislice tomography~\cite{moser2023idt}.

The code covers less than the method, since the general anisotropic tensor and the vectorial gradient are derived but not implemented.
The validation also leaves out the convergent Born series, the volumetric full-wave solver already used in tomography, whose comparison with the method is left to future work.
Finally, the method has a scale, which depends on the contrast.
For the high-contrast structures of nanophotonics, the converged vectorial solution addresses unit cells, supercells and objects of a few tens of wavelengths, not whole metasurfaces nor thick structures.
For these, a decomposition into domains or a dictionary of precomputed responses would have to take over.
Weak contrasts relax every constraint at once, with thicker slices, a sparser storage of the planes and solvers that store a few vectors, which opens much larger volumes (\cref{sec:conclusion}).

%% file: sections/conclusion.tex
\section{Conclusion}
\label{sec:conclusion}

We have refined the split-step beam propagation scheme into a full-wave method for the vectorial Maxwell equations, without giving up its structure.
Its propagator applies exact sub-steps, shears around a homogeneous reference, to the continuous state $(\Et, \Ht)$.
The boundary-value problem is solved for the backward amplitudes stored along the domain, as the fixed point of a round trip in which no component grows.

The same fixed point spans the whole range of split-step models.
It can be stopped after one or two round trips, run in the transfer form, or run in the real gauge of the surrounding medium with a filter on the evanescent orders.
It then gives the multislice scheme, the one-return approximation, the forward SSNP and the double pass of reflection-mode tomography.
Converged, it gives the solution of Maxwell's equations.
One implementation thus serves both the fast forward models of imaging and the rigorous solutions of nanophotonics.
On a given sample, it measures what each cheaper model neglects.

On phantoms of optical diffraction tomography, the converged vectorial solution is 9 to 40 times more accurate than the beam propagation method, in transmission and below a mirror.
It also gives the backscattered field that the forward models omit.
By contrast, the forward SSNP is not systematically more accurate than the beam propagation method, since its obliquity factor corrects the scattering of one polarization and overestimates that of the other.
It also fails on high-contrast beads.
On weak phantoms, two round trips come close to the converged solution in a fraction of its time.
On the high-contrast structures of nanophotonics, the method converges to rigorous coupled-wave analysis on a resonant grating and on nanopillars, at the level of the uncertainty of this reference.
On a pillar with scalloped sidewalls, it is 7 times faster than this modal method, since it follows the profile slice by slice.
On supercells of 100 pillars, it agrees with a time-domain solver on the deviation from the locally periodic approximation.
Solved from scratch, it costs about as much as this solver on a regular layout and two to three times more on a disordered one.
Starting from the solution of a nearby problem makes it up to six times faster than this time-domain solver.
The gauge controls the convergence without changing the solution, and a small imaginary part trades iterations for a splitting error that the slices control.

The method opens four directions, each built on the same operations.
The first is inverse problems.
The adjoint of a shear is a shear, so that the vectorial gradient needs no new ingredient.
With it come tomographic reconstructions whose forward model accounts for polarization and reflections, in transmission and in reflection mode.
With the warm start, it also makes the method a candidate for the inverse design of vectorial structures beyond the locally periodic approximation, which will be the subject of a separate work.
The second is scale.
In weakly scattering samples, the transfer form, implemented here for scalar fields, reduces the unknown to the planes at the ends of each component, and nothing grows when the backward components are carried forward.
Volumes of a hundred micrometers across and a few millimeters long, such as the elements written in glass by femtosecond lasers~\cite{barre2023apve}, should then come within reach.
The third is the solver.
A preconditioner built from a cheaper version of the same fixed point, on a coarser grid or with a more damped gauge, and the recycling of Krylov subspaces across solves should remove the growth of the cost with the window.
The fourth is the theory.
The rules that govern the gauge and the slicing are empirical here.
A convergence theory, for which the double-sweep Schwarz methods may offer a framework, would turn them into guarantees.
Finally, the general anisotropic tensor and the carrier for oblique incidence are derived and remain to be implemented, for tilted crystals and arbitrary angles of incidence.

%% file: sections/availability.tex
\phantomsection
\section*{Code and data availability}
\label{sec:availability}

The method is implemented in FPSS.jl, available at \url{https://github.com/anscoil/FPSS.jl}.
The repository also holds the notebooks that produce every result of this paper, together with their stored results, and the version used for this paper is archived at \url{https://doi.org/10.5281/zenodo.24791777}.

The notebooks, in \texttt{examples/notebooks}, recompute every result except the longest runs, from the references of the unit cells to the random supercells.
These are read back from the stored results unless the notebooks are asked to recompute them, and recomputing the supercells requires a GPU with 12~GB of memory.
Each notebook also contains material that this paper only summarizes.
\begin{itemize}
  \item Notebook 00 checks the installation, compares the slab with the Airy formula, and compares MSTM with the Mie theory.
  \item Notebooks 01 and 02 compute the tomographic phantoms.
    They show the field maps and the errors of every model, and study how the error on the backscattered field depends on the pixel.
  \item Notebook 03 treats the grating.
    It shows the spectra and the near fields, verifies the stiffness condition, studies the choice of the gauge, and shows the cases in which a solver reports convergence on a wrong result.
  \item Notebook 04 treats the unit cells.
    It shows their Jones matrices as the pillar rotates, and the convergence of FPSS with and without smoothing, and of FDTDX.
  \item Notebook 05 treats the supercells.
    It fits the local Jones matrices, compares the diffraction efficiencies, and studies the gauge, the size of the supercell, and the accuracy against time for several pixels and tolerances.
  \item Notebook 06 measures the warm start.
\end{itemize}
The reference codes are FMMAX 1.7.1, FDTDX 0.6.3 and miepython 3.3.1, which the conda environment of the repository installs.
MSTM 4.0 is built from a pinned commit by a script that applies the correction of its Mie truncation described in \cref{sec:results-tomography}.

%% file: sections/backmatter.tex
\section*{Funding}

The author received no specific funding for this work.

\section*{Disclosures}

The author declares no conflicts of interest.

\section*{Use of AI tools}
\label{sec:ai-statement}

The author conceived the method, which solves for the backward amplitudes as a fixed point, splits the medium around a homogeneous gauge and relies on Krylov solvers.
He designed and wrote the library FluxOptics~\cite{barre2026fluxoptics}, with Claude (Anthropic) used only for its documentation until September 2026.
Before that date, he alone implemented the scalar method, with its bidirectional component, its fixed point solved by Krylov methods and its gradient by the implicit function theorem.
For vectorial fields, he wrote the propagation in free space and derived the formulation of \cref{sec:theory-vectorial}.
The dated history of this code is public.
Its bidirectional part lies on the branches \texttt{poc/bidirectional-fixedpoint}, started in May 2026, and \texttt{dev/bidirectional} of FluxOptics, which are not merged into the main branch.
He presented the scalar method at JuliaCon 2026, on 14 August 2026~\cite{barre2026juliacon}, with the transmission and reflection spectra of a resonant grating compared with FMMAX.

Since September 2026, the author has used Claude, with its Opus and Sonnet models, as a programming and writing assistant, under his direction and within his architecture.
Claude wrote the vectorial component, on the model of the scalar one, and the GMRES solver with deflated restarting.
It also wrote the subpixel smoothing of the permittivity, the absorber of the scattered field at the edges of the window, and the scripts of the reference solvers and of the figures.
It designed the systematic tests, the examples and the diagnoses together with the author.
It condensed the derivation of \cref{sec:theory} and extended it to the general anisotropic case of \cref{app:anisotropic}.
It also identified the correspondence with the double-sweep Schwarz method discussed at the end of \cref{sec:bidirectional-fixedpoint}.
It drafted the text from the author's outline, decisions and revisions.

The author ran all the simulations and checked every result against independent reference solvers.
The results do not rest on the solvers written with Claude, since the true residual of the fixed point is recomputed independently of them and the solvers of Krylov.jl give the same solutions.
The author takes full responsibility for the content.

%% file: sections/appendix_general.tex
\section{Derived but not implemented}
\label{app:general}

\Cref{sec:theory} derives the scheme for media in which $z$ is a principal axis, around an isotropic reference.
The code used for the results handles oblique incidence only along the Fourier orders of the window.
We summarize here two extensions that are derived but not implemented, the general anisotropic tensor and reference, and a carrier for arbitrary oblique incidence.

\subsection{The general anisotropic case}
\label{app:anisotropic}

For a general tensor and a general reference, the derivation of \cref{sec:theory-vectorial} goes through unchanged up to the relations between the fields and the medium, which acquire the tilt of the principal axes with respect to $z$.
We write the tensor in blocks,
\begin{equation}
  \varepsilon = \begin{pmatrix} \varepsilon_{\perp\perp} & \varepsilon_{\perp z} \\ \varepsilon_{z\perp}\transp & \varepsilon_{zz} \end{pmatrix},
  \qquad
  \varepsilon_{\perp z} = \begin{pmatrix} \varepsilon_{xz} \\ \varepsilon_{yz} \end{pmatrix},
  \qquad
  \varepsilon_{z\perp} = \begin{pmatrix} \varepsilon_{zx} \\ \varepsilon_{zy} \end{pmatrix}.
  \label{eq:tensor-general}
\end{equation}
Solving $D_z = \varepsilon_{z\perp}\transp\Et + \varepsilon_{zz}E_z$ for $E_z$ and substituting the result into $\vect{D}_\perp = \varepsilon_{\perp\perp}\Et + \varepsilon_{\perp z}E_z$ gives, in place of \cref{eq:medium-relations},
\begin{equation}
  E_z = \varepsilon_{zz}^{-1}\Dzn - \tauz\transp\Et,
  \qquad
  \vect{D}_\perp = \epsbar\,\Et + \taup\Dzn,
  \label{eq:medium-relations-general}
\end{equation}
in which the medium enters only through four local quantities, computed at each point from $\varepsilon(\vect{r})$ without any derivative,
\begin{equation}
  \varepsilon_{zz}^{-1},
  \qquad
  \tauz = \frac{\varepsilon_{z\perp}}{\varepsilon_{zz}},
  \qquad
  \taup = \frac{\varepsilon_{\perp z}}{\varepsilon_{zz}},
  \qquad
  \epsbar = \varepsilon_{\perp\perp} - \frac{\varepsilon_{\perp z}\,\varepsilon_{z\perp}\transp}{\varepsilon_{zz}}.
  \label{eq:medium-quantities}
\end{equation}
The columns $\tauz$ and $\taup$ measure the tilt of the principal axes of the medium with respect to $z$ and coincide for a symmetric tensor.
The $2\times 2$ matrix $\epsbar$, the Schur complement of $\varepsilon_{zz}$ in $\varepsilon$, is the transverse permittivity seen at fixed $\Dzn$.
When $z$ is a principal axis, $\tauz$ and $\taup$ vanish, $\epsbar = \varepsilon_{\perp\perp}$, and \cref{eq:medium-relations} is recovered.
The generator remains linear in the four quantities.

We split the permittivity around a constant symmetric reference tensor $\varepsilon^{\mathrm{g}}$, whose blocks are $\er{\perp\perp}$, $\er{\perp z}$, $\er{z\perp}$ and $\er{zz}$.
In this reference, the four quantities take the constant values $1/\er{zz}$, $\tauz^{\mathrm{g}}$, $\taup^{\mathrm{g}}$ and $\epsbar^{\mathrm{g}}$.
The reference operator is still diagonal in the transverse Fourier basis, and for each $\kt$ it takes the form
\begin{equation}
  \op{M}_{\mathrm{g}} = \begin{pmatrix} \mat{W}_E & \mat{P} \\ \mat{Q} & \mat{W}_H \end{pmatrix},
  \label{eq:Mg-general}
\end{equation}
with the four $2\times 2$ blocks
\begin{align}
  \mat{P} &= -k_0\mat{R} + \frac{\kt\,\nck\transp}{k_0\,\er{zz}}, &
  \mat{W}_E &= -\kt\,(\tauz^{\mathrm{g}})\transp, \label{eq:Mg-E}\\
  \mat{Q} &= k_0\mat{R}\,\epsbar^{\mathrm{g}} - \frac{\kt\,\nck\transp}{k_0}, &
  \mat{W}_H &= \mat{R}\,\taup^{\mathrm{g}}\,\nck\transp. \label{eq:Mg-H}
\end{align}
The diagonal blocks $\mat{W}_E$ and $\mat{W}_H$ describe the transverse drift, or walk-off, of the field in a tilted anisotropic medium, and they vanish when $z$ is a principal axis of the reference.
The eigenvalues of $\op{M}_{\mathrm{g}}$ are the four roots $k_z$ of the dispersion relation of the reference, a polynomial of degree four in $k_z$ once $\kt$ is fixed.
We classify them as forward or backward according to the sign of their imaginary part, or of their $z$ flux for propagating modes.
The matrix $\op{M}_{\mathrm{g}}$ must be diagonalized numerically for every $\kt$, once per reference tensor.
Its eigenvalues no longer come in opposite pairs when the reference is tilted.
This classification into forward and backward modes is the only property that \cref{sec:bidirectional} requires of the reference, so the bidirectional scheme developed there applies here unchanged.

The perturbation involves the four quantities \cref{eq:medium-quantities} only through their contrasts with the reference, $\Delta(\varepsilon_{zz}^{-1}) = 1/\varepsilon_{zz} - 1/\er{zz}$, $\Delta\tauz = \tauz - \tauz^{\mathrm{g}}$, $\Delta\taup = \taup - \taup^{\mathrm{g}}$ and $\Delta\epsbar = \epsbar - \epsbar^{\mathrm{g}}$.
These contrasts should not be confused with the same quantities built from $\Deps$.
The evolution of the state takes the form $\partial_z\Psi = \ii(\op{M}_{\mathrm{g}} + \op{L} + \op{K} + \op{T})\Psi$, with
\begin{equation}
  \op{L}\Psi = \begin{pmatrix} -\ii\nablat\bigl(\Delta(\varepsilon_{zz}^{-1})\,\Dzn\bigr) \\ 0 \end{pmatrix},
  \qquad
  \op{K}\Psi = \begin{pmatrix} 0 \\ k_0\mat{R}\,\Delta\epsbar\,\Et \end{pmatrix},
  \qquad
  \op{T}\Psi = \begin{pmatrix} \ii\nablat\bigl(\Delta\tauz\transp\Et\bigr) \\ k_0\mat{R}\,\Delta\taup\,\Dzn \end{pmatrix}.
  \label{eq:LKT-general}
\end{equation}
The longitudinal coupling keeps its form.
The kick carries the contrast of $\epsbar$.
For a tilted anisotropy, this contrast contains the term $-k_0\mat{R}\,\Delta(\varepsilon_{\perp z}\varepsilon_{z\perp}\transp/\varepsilon_{zz})$, through which the longitudinal field returns part of $\Et$ into $\vect{D}_\perp$.
The transport $\op{T}$ is new.
It reads the field that it writes, and as a first-order transverse derivative it carries the contrast of the tilt, which is the residual walk-off of the medium with respect to the reference.
It vanishes wherever the medium has the same tilt as the reference, and in particular when $z$ is a principal axis of both.
For real symmetric tensors, the transport preserves the flux on its own, like the shears (\cref{app:flux}).

The transport is not a shear, since it reads the field that it writes, and $\op{T}^2 \neq 0$.
It mixes the two spaces like $\op{L}$ and is not nilpotent, so that its exponential can be evaluated neither as a diagonal product nor as a truncated series.
We integrate it over half a slice on each side of the shears, with the Cayley transform $\op{C}_k$, so that the product $\op{U}_k$ of \cref{eq:slice-map} becomes
\begin{equation}
  \op{U}_k = \op{C}_k\bigl(I + \tfrac{\ii\Dz}{2}\op{L}_k\bigr)\bigl(I + \ii\Dz\,\op{K}_k\bigr)\bigl(I + \tfrac{\ii\Dz}{2}\op{L}_k\bigr)\op{C}_k,
  \qquad
  \op{C}_k = \Bigl(I - \tfrac{\ii\Dz}{4}\op{T}_k\Bigr)^{-1}\Bigl(I + \tfrac{\ii\Dz}{4}\op{T}_k\Bigr).
  \label{eq:slice-map-general}
\end{equation}
The Cayley transform is a second-order approximation of $e^{\ii\op{T}_k\Dz/2}$ that retains the properties of the shears.
It is exactly invertible, its inverse being obtained by swapping its two factors.
It preserves the flux, because $\mat{J}\op{T}_k$ is Hermitian, which makes $\op{C}_k$ satisfy $\op{C}_k\adj\mat{J}\op{C}_k = \mat{J}$.
It is unconditionally stable, whereas an explicit Euler step would amplify every oscillating component, whatever $\Dz$.
Finally, for an operator $\op{N}$ whose square vanishes, it coincides with the exact exponential $e^{\ii\op{N}\Dz/2}$.
Indeed, $(I - \tfrac{\ii\Dz}{4}\op{N})^{-1} = I + \tfrac{\ii\Dz}{4}\op{N}$ when $\op{N}^2 = 0$, and the transform reduces to $I + \tfrac{\ii\Dz}{2}\op{N}$.
The scheme thus treats all sub-steps alike and evaluates them explicitly wherever this is exact.
The sequence remains symmetric, and the splitting error remains of second order.

In each slice, the four contrasts of \cref{eq:medium-quantities} replace the two of \cref{sec:theory-vectorial}.
Each Cayley factor also requires the solution of $(I - \tfrac{\ii\Dz}{4}\op{T}_k)x = y$.
This inner solve is cheaper than it looks, because both blocks of $\op{T}$ have a rank-one structure.
The $\Et$ block is the gradient of the scalar $\Delta\tauz\transp\Et$, and the $\Ht$ block is proportional to the scalar $\Dzn$, so that each solve reduces to a single scalar field governed by a first-order transverse operator.
An iterative solver applies this operator with a few FFTs per iteration.
We expect it to converge quickly when $\Dz\,|\kt|\,|\Delta\tauz|$ and $\Dz\,|\kt|\,|\Delta\taup|$ are small, which a reference that carries the dominant tilt of the medium helps to achieve.

Besides tilted crystals, a three-dimensional subpixel smoothing would also need the general case.
A horizontal interface, with $\vect{n}$ along $z$, keeps $z$ a principal axis of \cref{eq:smoothing}, with the harmonic mean in $\tilde\varepsilon_{zz}$.
An inclined wall, whose normal has both a transverse and a $z$ component, gives $\tilde\varepsilon$ the coupling terms $(\langle\varepsilon^{-1}\rangle^{-1} - \langle\varepsilon\rangle)\,n_\perp n_z$, which tilt its principal axes away from $z$ and bring in the transport.
The slice-by-slice smoothing of \cref{sec:theory-discretization} avoids it.

\subsection{A carrier for oblique incidence}
\label{app:oblique}

At oblique incidence, the field carries a fast transverse phase, which would require a fine grid and would alias at large angles.
We factor this phase out with a carrier whose transverse wavevector $\vect{k}_{\mathrm{c}}$ is that of the incident field, writing $\Psi(\vect{r}) = e^{\ii \vect{k}_{\mathrm{c}} \cdot \vect{r}_\perp}\, \tilde{\Psi}(\vect{r})$.
This is a change of variable, valid for any structure.
The carrier commutes with the pointwise products of the perturbation, and every transverse derivative acts on the envelope $\tilde\Psi$ as $\nablat + \ii \vect{k}_{\mathrm{c}}$.
The scheme for the envelope is therefore the same as before, up to a shift $\kt \to \kt + \vect{k}_{\mathrm{c}}$ of the Fourier grid wherever $\kt$ appears, in $\op{M}_{\mathrm{g}}$, in $\nck$, $\Dzn$ and $\Hn_z$, and in the gradients of $\op{L}$ and $\op{T}$.
The grid then samples the spectrum around the direction of incidence rather than around the normal, as the shifted kernels used for oblique angular-spectrum propagation do.

A single carrier serves both directions of propagation.
Reflection, like transmission, keeps the transverse wavevector of the specular component and only adds to it the wavevectors diffracted by the structure.
The backward field is thus centered on the same $\vect{k}_{\mathrm{c}}$ as the forward field, and for a periodic structure both occupy the same comb $\vect{k}_{\mathrm{c}} + \vect{G}$ of reciprocal lattice vectors $\vect{G}$.
For a transversely periodic structure illuminated by a plane wave, the Bloch theorem makes the envelope exactly periodic, and the periodic boundary conditions of the FFT are then exact.
For a non-periodic structure, the envelope must be negligible at the edges of the window, as it must without a carrier.

\section{Complements to the formulation}
\label{app:complements}

This appendix proves the conservation of the flux and gives the details of the correspondences of \cref{tab:hierarchy}.

\subsection{Conservation of the flux}
\label{app:flux}

We show that the generator $\op{M}$ preserves the flux $\mathcal{P}$ of \cref{eq:flux}, and that each of its parts does so on its own, so that every sub-step of the splitting preserves it too.
The permittivity is real and symmetric and the reference is real.

Let $\op{F}$ be the generator $\op{M}$ or one of its parts, and $\Psi$ a solution of $\partial_z\Psi = \ii\op{F}\Psi$.
The flux is preserved when $\partial_z\mathcal{P} = 0$ for every such solution.
Differentiating $\mathcal{P} = \tfrac{1}{2}\inner{\Psi}{\mat{J}\Psi}$ gives
\begin{equation}
  \partial_z\mathcal{P}
  = \tfrac{1}{2}\bigl(\inner{\ii\op{F}\Psi}{\mat{J}\Psi} + \inner{\Psi}{\mat{J}\,\ii\op{F}\Psi}\bigr)
  = \tfrac{\ii}{2}\inner{\Psi}{(\mat{J}\op{F} - \op{F}\adj\mat{J})\Psi}.
\end{equation}
The matrix $\mat{J}$ is real and symmetric, since $\mat{R}\transp = -\mat{R}$, and therefore Hermitian.
Hence $(\mat{J}\op{F})\adj = \op{F}\adj\mat{J}$, and the operator in the bracket is $\mat{J}\op{F} - (\mat{J}\op{F})\adj$.
If $\mat{J}\op{F}$ is Hermitian, this operator vanishes and the flux is preserved.
Conversely, if $\partial_z\mathcal{P} = 0$ for every $\Psi$, this operator vanishes, since a quadratic form that vanishes on every complex vector is zero.
The flux is thus preserved if and only if $\mat{J}\op{F}$ is Hermitian.

To check this condition, we write $\op{F}$ in blocks acting on $(\Et, \Ht)$,
\begin{equation}
  \op{F} = \begin{pmatrix} \op{A} & \op{B} \\ \op{B}' & \op{D} \end{pmatrix},
  \qquad
  \mat{J}\op{F} = \begin{pmatrix} -\mat{R}\op{B}' & -\mat{R}\op{D} \\ \mat{R}\op{A} & \mat{R}\op{B} \end{pmatrix}.
\end{equation}
$\mat{J}\op{F}$ is Hermitian when its diagonal blocks are Hermitian and its off-diagonal blocks are adjoint to each other.
With $\mat{R}\adj = -\mat{R}$, this gives three independent conditions, $\mat{R}\op{B}'$ Hermitian, $\mat{R}\op{B}$ Hermitian and $\mat{R}\op{A} = \op{D}\adj\mat{R}$.
Each part of the generator fills only some of the blocks, and we check them part by part.

For the kick, only $\op{B}'$ is nonzero, and $\mat{R}\op{B}' = -k_0\Delta\epsbar$ is Hermitian because the Schur complement of a real symmetric tensor is real and symmetric.
It reduces to $-k_0\Deps_{\perp\perp}$ when $z$ is a principal axis.
For the longitudinal coupling and the transport, we write $\Dzn = -(\ii/k_0)\,\nablat\cdot(\mat{R}\Ht)$ and use the adjoint $(\nablat\cdot\mat{R})\adj = \mat{R}\nablat$, which holds for fields that are periodic or vanish at the edges of the window.
The longitudinal coupling fills only $\op{B}$, and gives $\mat{R}\op{B} = -k_0^{-1}\,\mat{R}\nablat\,\Delta(\varepsilon_{zz}^{-1})\,\nablat\cdot\mat{R}$, which is Hermitian because $\Delta(\varepsilon_{zz}^{-1})$ is real.
The transport fills $\op{A}$ and $\op{D}$, and gives $\mat{R}\op{A} = \ii\mat{R}\nablat(\Delta\tauz\transp\,\cdot\,)$ and $\op{D}\adj\mat{R} = \ii\mat{R}\nablat(\Delta\taup\transp\,\cdot\,)$, which coincide because $\tauz = \taup$ for symmetric tensors.
The reference operator $\op{M}_{\mathrm{g}}$ is the generator of a lossless homogeneous medium, and $\mat{J}\op{M}_{\mathrm{g}}$ is Hermitian as well.

Since $\op{M} = \op{M}_{\mathrm{g}} + \op{L} + \op{K} + \op{T}$, the operator $\mat{J}\op{M}$ is a sum of Hermitian operators, hence Hermitian, and the propagation preserves the flux.
Each sub-step of the splitting preserves it too.
The reference step and the shears are the exact exponentials of $\op{M}_{\mathrm{g}}$, $\op{K}$ and $\op{L}$.
The step of the transport, $\op{C}_k$ of \cref{eq:slice-map-general}, satisfies $\op{C}_k\adj\mat{J}\op{C}_k = \mat{J}$, because $(I + a\op{T})\adj\mat{J}(I + a\op{T}) = (I - a\op{T})\adj\mat{J}(I - a\op{T})$ for an imaginary $a$ when $\mat{J}\op{T}$ is Hermitian.

\subsection{The correspondences of the hierarchy}
\label{app:hierarchy}

The correspondences of \cref{tab:hierarchy} designate the closest variant rather than an identity.
Most differ from the literature only by the propagator, such as FPSS-S1, whose forward pass computes the transmitted field alone, at half the cost of the round trip.
Its evanescent components decay naturally in the modal basis.
We detail here the correspondence with the SSNP, which differs by more.

The forward SSNP used in tomography~\cite{lim2019,zhu2022} propagates the whole state as an initial-value problem from the incident field alone.
The backward components generated in the volume are thus carried toward $+z$ and keep interacting with the following slices.
The evanescent components are cut to prevent their growth, and the backward part is removed at the output.
This is the forward pass of FPSS-T1, whose transmitted field is therefore that of the SSNP.
The SSNP imposes a zero reflected field at the input, instead of a zero incoming field at the output, and it computes no reflected field.
The backward pass of FPSS-T1 does.
It replaces the backward part of the output state by what the end of the domain sends back, the reflection of the transmitted part, which is zero in a matched medium and its opposite on a perfect mirror.
It then propagates this state back to the input by the same transfer scheme.
Its reflected field is thus what the SSNP gives when run backward from the field that it computed at the output, once the condition on the backward part is imposed there.
This reflected field is not an output of the SSNP but a first estimate, from which FPSS-T iterates on the reflected field at the input.

%% file: sections/appendix_implementation.tex
\section{Implementation}
\label{app:implementation}

This appendix details the implementation that \cref{sec:implementation} outlines.
It describes the organization of the code, the cost of a round trip, the Krylov solvers, the absorbing band and the low-pass filter, and the fill fraction of the subpixel smoothing.
The documentation of FPSS.jl and the comments of its source give further details.

\subsection{Components and system}
\label{app:implementation-system}

An optical system is a sequence of components between two sources, one in the input medium and the other in the output medium.
A bulk component holds the permittivity of a domain sampled in slices and carries its own reference medium.
Between two consecutive components, the system inserts a flat interface between their references, which applies the transmission and reflection coefficients of every mode in the scattering form of \cref{sec:bidirectional-amplitudes}.
When the references differ from the physical media on either side, this interface represents no physical discontinuity.
The state is continuous across it, and only the basis of the amplitudes changes.
Each component and each interface contributes its stored amplitudes to the unknown of the fixed point.
The system runs the round trip by calling the forward pass of every component in order, then their backward passes in reverse order.
Free-space propagation is itself a component, whose modal step is exact over any distance.
A perfect mirror is an interface whose reflection coefficient is $-1$ on every mode.

\subsection{Cost and memory}
\label{app:implementation-cost}

Between two shears, the state is kept in Fourier space, where the modal step and the longitudinal fields are pointwise.
A slice of the vectorial component then costs sixteen two-dimensional FFTs of one field per round trip, eight in each pass, four for the kick and two for each half of the longitudinal coupling.
The pointwise operations that follow one another run fused in four kernels per slice.
On a grid of $N_x \times N_y$ pixels with $N_z$ slices stored every $n_{\mathrm{st}}$, the unknown holds about $2N_xN_yN_z/n_{\mathrm{st}}$ complex numbers per incident field.
The forward pass also writes forward amplitudes for the backward pass, which take as much memory again.
For the supercells of \cref{sec:results-supercells}, a round trip takes about 0.2~s per incident field on the GPU, and the unknown holds 17 million complex numbers.
Each vector of the Krylov basis has the size of the unknown.
A short-recurrence method stores a handful of them, whereas GMRES-DR stores 40 to 120 on the nanophotonic structures of \cref{sec:results}, which is why the solver sets the memory.

\subsection{Krylov solvers}
\label{app:implementation-solver}

The solver sees the linear operator $\vect{v} \mapsto \vect{v} - \op{G}\vect{v}$, and each product runs a round trip with zero incident fields.
The right-hand side is the residual of one round trip with the incident fields, from the initial guess, usually zero.
The standard Krylov methods are available, together with our own implementation of GMRES with deflated restarting~\cite{morgan2002}.
At each restart, it keeps the harmonic Ritz vectors associated with the eigenvalues of $I - \op{G}$ closest to the origin, which belong to the slowest components of the iteration.
The Arnoldi process orthogonalizes $\op{G}\vect{v}$ rather than $\vect{v} - \op{G}\vect{v}$, which spans the same subspace and avoids subtracting a vector that is mostly $\vect{v}$ itself.
The basis can be stored in reduced precision while every product with it is computed in the working precision, as in compressed-basis GMRES~\cite{aliaga2023}.
The residual that GMRES-DR estimates then drifts from the true one.
When the estimate reaches the tolerance, the solver therefore computes the true residual with one more product, and it continues if this residual is still too large.
Incident fields that share the wavelength and the grid, such as the two polarizations, form a batch, to which the round trip is applied at once.
Each element of the batch runs its own solver, so that it makes exactly the iterations that it would make alone.
On the GPU, each product replays a recorded graph of the round trip, without the cost of launching its many small kernels.

IDR($s$)~\cite{sonneveld2008} comes from IterativeSolvers.jl.
On the phantoms of \cref{sec:results-tomography}, it gives the errors of the other solvers with about as many products as BiCGSTAB.
For the bead below the mirror, where BiCGSTAB does not converge in 1500 iterations, it converges in 71 to 81 products, against 67 for GMRES-DR.
This count varies by a few products from one run to the next, since IDR($s$) draws its shadow space at random.
It stores about $3s + 5$ vectors in the working precision, 17 to 29 for $s = 4$ and 8, since this implementation offers no storage in reduced precision.
On the cell, whose vectors take about 600~MB each, it therefore exceeds 12~GB, where BiCGSTAB fits.

\subsection{Absorbing band and low-pass filter}
\label{app:implementation-isolated}

Two optional additions to the round trip lie outside the slice model of \cref{sec:theory}.
The first is an absorbing band for the field scattered by an isolated object, which the periodic window would otherwise send back through the opposite edge.
The component receives an analytic background, such as the incident plane wave and, in front of a mirror, its reflection.
The background is the solution without the object, a sum of terms that each have a transverse pattern on the grid and a phase $e^{\ii k_z z}$.
The user supplies it, since the component does not know the source or the system around it.
On the plane of each slice, in both passes, the transverse fields are replaced by the background plus $m$ times their difference with it.
Here $m = e^{-\alpha\Dz} \le 1$, and $\alpha$ grows quadratically across a band of 2 or 3~\textmu m along the edges of the window.
This damping acts on the electric and magnetic fields together and pointwise, so that it does not change their direction of propagation.
The operation on the transverse fields reads $m\,\Psi + (1 - m)\,\Psi_{\mathrm{b}}$, where $\Psi_{\mathrm{b}}$ is the background.
The first term is a mask, which belongs to $\op{G}$.
The second does not depend on the field, so it joins the right-hand side $\vect{b}$ and the products by $\op{G}$ leave it out.
A lossy permittivity in the band would fail, since the backward pass applies the inverse shears, which turn the loss into a gain.
The results do not depend on the width or the strength of the band within reasonable limits.
The second addition is the low-pass filter of \cref{sec:bidirectional-hierarchy}, which sets to zero, after each modal step, the orders beyond $|\kt| = k_{\mathrm{cut}}$.
It keeps the truncations finite where an order evanescent in the reference propagates in the structure, as in the cell of \cref{sec:results-tomography}.
It can also reduce the number of iterations of the converged solution, but it then changes the problem rather than its discretization.

\subsection{Fill fraction of the subpixel smoothing}
\label{app:implementation-smoothing}

The fill fraction of a pixel cut by a wall is computed from the tangent line of the wall at the nearest point.
The tangent line slightly overestimates the area of a convex structure.
We move it inward by the mean sagitta of the wall over the pixel, $(\Delta x^2 n_y^2 + \Delta y^2 n_x^2)/(24\,r)$, where $r$ is the radius of curvature of the wall, which removes this excess to second order.